\providecommand{\docstyle}{1} 
\ifnum\docstyle=0
    \documentclass[final,5p,times,twocolumn]{elsarticle}
    \journal{Computers \& Security}
    \biboptions{sort&compress}
\else
    \documentclass[10pt,journal]{IEEEtran}
    \usepackage[nocompress]{cite}
\fi
\usepackage[british]{babel}
\usepackage[nolist]{acronym}
\usepackage{amssymb,amsfonts}
\usepackage{graphicx}
\usepackage{textcomp}
\usepackage[dvipsnames]{xcolor}
\usepackage{hyperref}

\usepackage{amsmath}
\usepackage{algorithm}
\usepackage{algpseudocode} 
\usepackage{wasysym}
\usepackage{pgfplots}

\usepackage{booktabs} 
\pgfplotsset{compat=1.18} 
\usepackage{multirow}
\usepackage{tikz}
\usetikzlibrary{arrows.meta}
\usepackage{subcaption}
\usepackage{makecell}
\usepackage{arydshln}
\usepackage[normalem]{ulem}
\usepackage{flushend} 
\usetikzlibrary{arrows.meta, calc, positioning,patterns}

\definecolor{cb_india}{HTML}{e5af53}
\definecolor{cb_cyan}{HTML}{0173b2}
\definecolor{cb_aquamarine}{HTML}{029e73}
\definecolor{cb_lilac}{HTML}{cc78bc}
\definecolor{cb_caramel}{HTML}{C91F37}
\definecolor{cb_dandelion}{HTML}{ece133}
\definecolor{cb_yellow}{HTML}{ede132}
\definecolor{cb_blue}{HTML}{0072b2}
\definecolor{cb_red}{HTML}{d55f01}

\definecolor{Charcoal Gray}{HTML}{1C1C1C}
\definecolor{Lavender Gray}{HTML}{6E75A4}
\definecolor{Prussian Blue}{HTML}{113285}
\definecolor{Tapestry Blue}{HTML}{0C4842}
\definecolor{Marine Blue}{HTML}{0D5661}
\definecolor{Midnight Blue}{HTML}{0B1013}
\definecolor{Smoke Blue}{HTML}{577C8A}
\definecolor{Marigold}{HTML}{FFB11B}
\definecolor{Raspberry Red}{HTML}{8E354A}
\definecolor{Tomato Red}{HTML}{F75C2F}
\definecolor{Malachite Green}{HTML}{227D51}

\def\BibTeX{{\rm B\kern-.05em{\sc i\kern-.025em b}\kern-.08em
    T\kern-.1667em\lower.7ex\hbox{E}\kern-.125emX}}
\begin{document}
\begin{acronym}[ModernBERT-large]
    \acro{aa}[AA]{Adversarial Attacks}
    \acro{aml}[AML]{Adversarial Machine Learning}
    \acro{c2}[C2]{Command and Control}
    \acro{dl}[DL]{Deep Learning}
    \acro{dpi}[DPI]{Deep Packet Inspection}
    \acro{gelu}[GELU]{Gaussian Error Linear Unit}
    \acro{gmm}[GMM]{Gaussian Mixture Model}
    \acro{ech}[ECH]{Encrypted Client Hello}
    \acro{iat}[IAT]{Inter Arrival Time}
    \acro{idr}[IDR]{Insertion of Dummy Records}
    \acro{ml}[ML]{Machine Learning}
    \acro{mac}[MAC]{Message Authentication Code}
    \acro{sni}[SNI]{Server Name Indication}
    \acro{ssl}[SSL]{Secure Socket Layer}
    \acro{tls}[TLS]{Transport Layer Security}    
    \acro{ourtool}[ARTS]{AML-Robust TLS Sentinel}
    \acro{arr}[ARR]{Altered Record Rate}
    \acro{inp}[INP]{Injection of Noise Perturbations}
    \acro{ibr}[IBR]{Insertion of Benign Records}
    \acro{hpo}[HPO]{Handshake Protocol Obfuscation}
    \acro{doh}[DoH]{DNS over HTTPS}
    \acro{pcap}[PCAP]{Packet Capture}
    \acro{mlp}[MLP]{Multi-Layer Perceptron}
    \acro{auc}[AUC]{Area Under the Curve}
    \acro{rf}[RF]{Random Forest}
    \acro{dtc}[DTC]{Decision Tree Classifier}
    \acro{sok}[SoK]{Systematisation of Knowledge}
    \acro{tp}[TP]{True Positive}
    \acro{tn}[TN]{True Negative}
    \acro{fp}[FP]{False Positive}
    \acro{fpr}[FPR]{False Positive Rate}
    \acro{fn}[FN]{False Negative}
    \acro{fnr}[FNR]{False Negative Rate}
    \acro{ccs}[CCS]{ChangeCipherSpec}
\end{acronym}
\ifnum\docstyle=0
    \newcommand{\papertitle}{Beyond the Handshake: Unsupervised C2 Detection in TLS 1.3}
\else
    \newcommand{\papertitle}{Beyond the Handshake: Unsupervised\\C2 Detection in TLS 1.3}
\fi

\newcommand{\paperaffiliation}{Center for Cybersecurity, Fondazione Bruno Kessler, Italy}

\ifnum\docstyle=0
    \begin{frontmatter}
    \title{\papertitle}
    \author{Elia Ziviani}
    \author{Salvatore Manfredi}
    \author{Riccardo Germenia}
    \author{Roberto Doriguzzi-Corin}
    \address{\paperaffiliation}
\else
    \bstctlcite{IEEEexample:BSTcontrol}
    \title{\papertitle}
    \author{Elia Ziviani, Salvatore Manfredi, Riccardo Germenia, Roberto Doriguzzi-Corin\\
        \small\textit{\paperaffiliation}}
    \maketitle
\fi

\begin{abstract}
The increasing adoption of \acs{tls}~1.3 severely limits the plaintext information available for network inspection, making the detection of \ac{c2} communications particularly challenging.
\ac{c2} denotes the encrypted channels through which an adversary maintains remote control over an already compromised host, issuing commands to it and collecting data in return.
Existing approaches either rely on handshake fields that are progressively encrypted (fingerprinting), require active interaction with the target server (active probing), or depend on brittle side-channel features that an adversary can manipulate through protocol-compliant obfuscation (anomaly detection).
Although some state-of-the-art flow-based classifiers approach the detection of fully encrypted traffic, they are not designed to be robust to protocol-compliant obfuscation, and degrade sharply when facing obfuscated communications.

We propose \acs{ourtool} (\aclu{ourtool}), an unsupervised framework for detecting \ac{c2} traffic in \acs{tls}~1.3 flows using only behavioural flow metadata. It uses contrastive learning to compare original and obfuscated versions of the same flow, learning behavioural patterns that persist under protocol-compliant obfuscation. \acs{ourtool} learns a profile of benign behaviour from unlabelled flows and flags deviations from this profile as potential \ac{c2} traffic. In experiments on over 815,000 \acs{tls}~1.3 flows, \acs{ourtool} achieves a mean F1-score above $0.97$, with a variation of only $0.31$ percentage points across the seven evaluation scenarios. This robustness, combined with the ability to train and recalibrate the detector without manual labelling or decryption, makes \acs{ourtool} practical to deploy and maintain in operational networks.
\end{abstract}

\ifnum\docstyle=0
    \begin{keyword}
    Network Security \sep \ac{tls} \sep Anomaly Detection \sep Command and Control
    \end{keyword}
    \end{frontmatter}
\else
    \begin{IEEEkeywords}
    Network Security, \ac{tls}, Anomaly Detection, Command and Control
    \end{IEEEkeywords}
\fi

\section{Introduction}\label{sec:intro}

The \ac{tls} protocol has become the standard for protecting communications over the Internet, evolving through four major versions up to \acs{tls}~1.3~\cite{tls13}.
Compared to its predecessors, \acs{tls}~1.3 introduces the encryption of almost all handshake messages after the \texttt{ServerHello}, including certificates and most extensions.
Although the user privacy enhancement, it is drastically reduced the plaintext information available to network inspection tools.
The standardisation of \acf{ech} (RFC~9849, March~2026~\cite{ech}) further restricts handshake visibility by encrypting the \texttt{ClientHello}, including the actual destination hostname, thereby rendering fingerprinting techniques relying on the destination \ac{sni} ineffective~\cite{kahana2026fast}.

This progressive encryption touches also the detection of \ac{c2} communications: once only flow-level metadata remain observable, classifiers relying on deterministic signatures or plaintext handshake fields become structurally ineffective. An attacker can further obscure the observable patterns of \ac{c2} traffic without violating the \ac{tls}~1.3 specification, for example by padding records to disguise message lengths or varying the intervals between transmissions to mask regular timing patterns.

Prior detection methods show two sources of fragility. They rely on fixed sets of features derived from plaintext handshake fields, low-level flow metadata, or both. \acs{tls}~1.3 and \ac{ech} can conceal handshake fields, while attackers can alter observable flow metadata through protocol-compliant obfuscation.
For instance, the work by Barradas~et~al.~\cite{10.1145/3678890.3678921} proposes the classifiers \textit{C-CERT} and \textit{C-BEHAV}.
\textit{C-CERT} classifies a communication from the inferred size of the server certificate, while \textit{C-BEHAV} uses the lengths and directions of application-data records.
On unobfuscated traffic, including both benign and C2 flows, \textit{C-BEHAV} classifies every flow correctly, whereas \textit{C-CERT} detects every C2 flow but also flags some benign flows as malicious.
Both detectors, however, lose most malicious detections under protocol-compliant, handshake-targeted obfuscation. \textit{C-CERT}, in particular, can be evaded by artificially inflating the certificate size (e.g., through extensions padding), while \textit{C-BEHAV} is evaded by altering the records in its fixed observation window with protocol-compliant transformations.
Another example is the \textit{reverse-shell detector} of Kapustin~et~al.~\cite{reverse_shell_anomaly}, which flags malicious TLS sessions from per-message size and frequency anomalies. Its effectiveness can be attenuated by padding and rate manipulation, which reshape those distributions without altering the underlying C2 semantics. MV-TFNet~\cite{MV-TFNET} analyses temporal and spectral patterns across multiple flows between a host and a server. Although the authors use adaptive data augmentation during training, they do not separately evaluate detection under deliberate traffic obfuscation.

In this paper, we propose \acs{ourtool} (\aclu{ourtool}), an unsupervised framework for detecting \ac{c2} traffic in \acs{tls}~1.3 using only behavioural flow metadata. \acs{ourtool} trains a Transformer encoder through contrastive learning with \ac{c2}-aware data augmentation. By encouraging the encoder to produce similar representations for original and obfuscated versions of the same flow, the training process emphasises behavioural patterns that persist under protocol-compliant obfuscation. Global max pooling summarises the encoder outputs in a fixed-length embedding, reducing the detector's reliance on where these patterns appear within a flow.

To distinguish benign traffic from potential \ac{c2} traffic without labels, \acs{ourtool} fits a two-component \ac{gmm} to the embeddings of unlabelled flows. Assuming that benign flows predominate, the framework estimates a profile of benign behaviour and scores flows according to how much they deviate from it. It then sets the detection threshold using the upper tail of the anomaly scores for flows inferred to be benign. Flows that exceed this threshold are flagged as potential \ac{c2} traffic. Both model fitting and threshold calibration use unlabelled traffic.

Our design choices make \ac{ourtool} practical to deploy and maintain in operational networks, where unlabelled traffic is readily available but obtaining labelled examples of \ac{c2} traffic can be difficult.

\acs{ourtool} is evaluated on a corpus of over 815,000 \acs{tls} 1.3 flows collected from five sources. \acs{ourtool} achieves an F1-score of approximately $0.97$ across seven evaluation scenarios, covering unobfuscated traffic and six forms of protocol-compliant obfuscation.

The main contributions of this work can be summarised as follows:
\begin{itemize}
    \item \textbf{An unsupervised framework for C2 detection} that uses only flow metadata and requires no decryption, even for \acs{tls}~1.3 connections with \ac{ech} enabled.
    \item \textbf{Empirical evidence that the learned flow representations support robust C2 detection under obfuscation.} The mean F1-score of \ac{ourtool} varies by $0.31$ percentage points across the seven evaluation scenarios, with supporting temperature, sensitivity and post-hoc decision analyses.
    \item \textbf{A C2-aware augmentation methodology} that generates protocol-compliant adversarial traffic to improve model robustness against evasion attacks while preserving accuracy on unobfuscated traffic.
    \item \textbf{Source code} publicly available to support reproducibility and future research \cite{ArtsRepo}.
\end{itemize}

The remainder of this paper is organised as follows.
Section~\ref{sec:background} introduces the necessary background on \ac{c2} communications, \acs{tls}, and contrastive learning.
Section~\ref{sec:threat_model} formalises the adversarial model considered in this work.
Section~\ref{sec:related} reviews existing approaches to encrypted traffic analysis and identifies their limitations.
Section~\ref{sec:methodology} presents the proposed architecture in detail.
Section~\ref{sec:setup} describes the experimental framework and datasets, while Section~\ref{sec:results} presents the results.
Section~\ref{sec:discussion} discusses the limitations of metadata-based detection.
Finally, Section~\ref{sec:conclusions} concludes the paper.
\section{Background}\label{sec:background}
This section explains how \ac{c2} channels operate and why they matter for network monitoring, describes how \ac{tls} establishes a secure session, and introduces contrastive learning.

\subsection{Command and Control Communications}\label{sec:background-c2}
A \ac{c2} channel is the modality through which an adversary operates on a host it has already compromised. 
It is established after the initial access and persists until the link expires, letting the attacker direct the compromised system remotely, and not only at the moment of infection.
The channel carries two typologies of messages: \textit{commands}, the instructions the attacker issues to the implant running on the target (perform operations, configurations update, download/run a component), and \textit{returns}, everything that flows back (from executed operations outcomes to data/credentials collected on the host).
This exchange enables the adversary to actively control the compromised system. Although the payload remains encrypted, the underlying request--response patterns remain observable and provide the basis for the detection approach proposed in this paper.

\subsection{Transport Layer Security}\label{sec:background-tls}
\ac{tls} is a suite of cryptographic protocols that ensure confidentiality, integrity, non-replayability and authentication to the communication between two parties. 
First published in 1999~\cite{tls10} as a standardised update to \ac{ssl} 3.0~\cite{sslconsensus}, \ac{tls} 1.0 has seen three upgrades: v1.1~\cite{tls11}, v1.2~\cite{tls12} and v1.3~\cite{tls13}, with each version adding new features, deprecating unsecure mechanisms and strengthening the overall security.
\ac{tls} negotiates session parameters through the handshake subprotocol. During this stage, client and server exchange mandatory and optional information to authenticate each other and establish the cryptographic algorithms to be used. The main difference between \ac{tls} 1.3 and earlier versions' handshakes is the number of required round-trips: whereas \ac{tls} 1.2 and older versions require two RTTs to complete the handshake, \ac{tls} 1.3 only needs one.

\begin{figure}[t!]
    \centering
    \resizebox{\linewidth}{!}{%
    \begin{tikzpicture}[
        yscale=0.6,
        xscale=0.4,
        msg/.style={fill=white, font=\small\sffamily, inner sep=2pt},
        group/.style={font=\small\bfseries\sffamily, align=left},
        cli/.style={thick, red!85!black},
        srv/.style={thick, blue!65}
    ]

        \node (client) [font=\large\bfseries\sffamily] {\texttt{Client}};
        \node (server) [right=4.5cm of client, font=\large\bfseries\sffamily] {\texttt{Server}};

        \coordinate (CL) at (client.south);
        \coordinate (SL) at (server.south);

        \draw [cli] (CL) -- +(0,-8.4);
        \draw [srv] (SL) -- +(0,-8.4);

        \draw [-{Stealth}, cli] ($(CL)+(0,-0.9)$) --
            node[msg, midway] {\texttt{ClientHello}}
            ($(SL)+(0,-0.9)$);

        \draw [{Stealth}-, srv] ($(CL)+(0,-2.1)$) --
            node[msg, midway] {\texttt{ServerHello}}
            ($(SL)+(0,-2.1)$);

        \draw [{Stealth}-, srv] ($(CL)+(0,-3.5)$) --
            node[msg, midway] {\texttt{Extensions}}
            ($(SL)+(0,-3.5)$);

        \draw [{Stealth}-, srv] ($(CL)+(0,-4.5)$) --
            node[msg, midway] {\texttt{Certificate}}
            ($(SL)+(0,-4.5)$);

        \coordinate (Fm) at ($(CL)!0.5!(SL)+(0,-5.9)$);
        \draw [{Stealth}-, srv] ($(CL)+(0,-5.9)$) -- (Fm);
        \draw [-{Stealth}, cli] (Fm) -- ($(SL)+(0,-5.9)$);
        \node [msg] at (Fm) {\texttt{Finished}};

        \coordinate (Am) at ($(CL)!0.5!(SL)+(0,-7.1)$);
        \draw [{Stealth}-, srv] ($(CL)+(0,-7.1)$) -- (Am);
        \draw [-{Stealth}, cli] (Am) -- ($(SL)+(0,-7.1)$);
        \node [msg] at (Am) {\texttt{Application Data}};

        \draw [decorate, decoration={brace, amplitude=8pt}, yellow!60!black, thick]
            ($(SL)+(0.3,-0.4)$) -- ($(SL)+(0.3,-1.4)$)
            node [group, text=yellow!50!black, midway, xshift=1.0cm] {\texttt{ECH}};

        \draw [decorate, decoration={brace, amplitude=8pt}, green!50!black, thick]
            ($(SL)+(0.3,-3.0)$) -- ($(SL)+(0.3,-5.0)$)
            node [group, text=green!40!black, midway, xshift=1.2cm] {\texttt{TLS 1.3}\\\texttt{only}};

        \draw [decorate, decoration={brace, amplitude=8pt}, violet!70!black, thick]
            ($(SL)+(0.3,-5.4)$) -- ($(SL)+(0.3,-7.6)$)
            node [group, text=violet!70!black, midway, xshift=1.2cm] {\texttt{TLS 1.2\,+}};

    \end{tikzpicture}
    }
    \caption{Simplified comparison of \ac{tls} handshakes, highlighting the technologies used to protect \ac{tls} communication.\\Red arrows: c2s messages - Blue arrows: s2c messages.}
    \label{fig:tls_handshakes}
    \vspace{-0.5cm}
\end{figure}
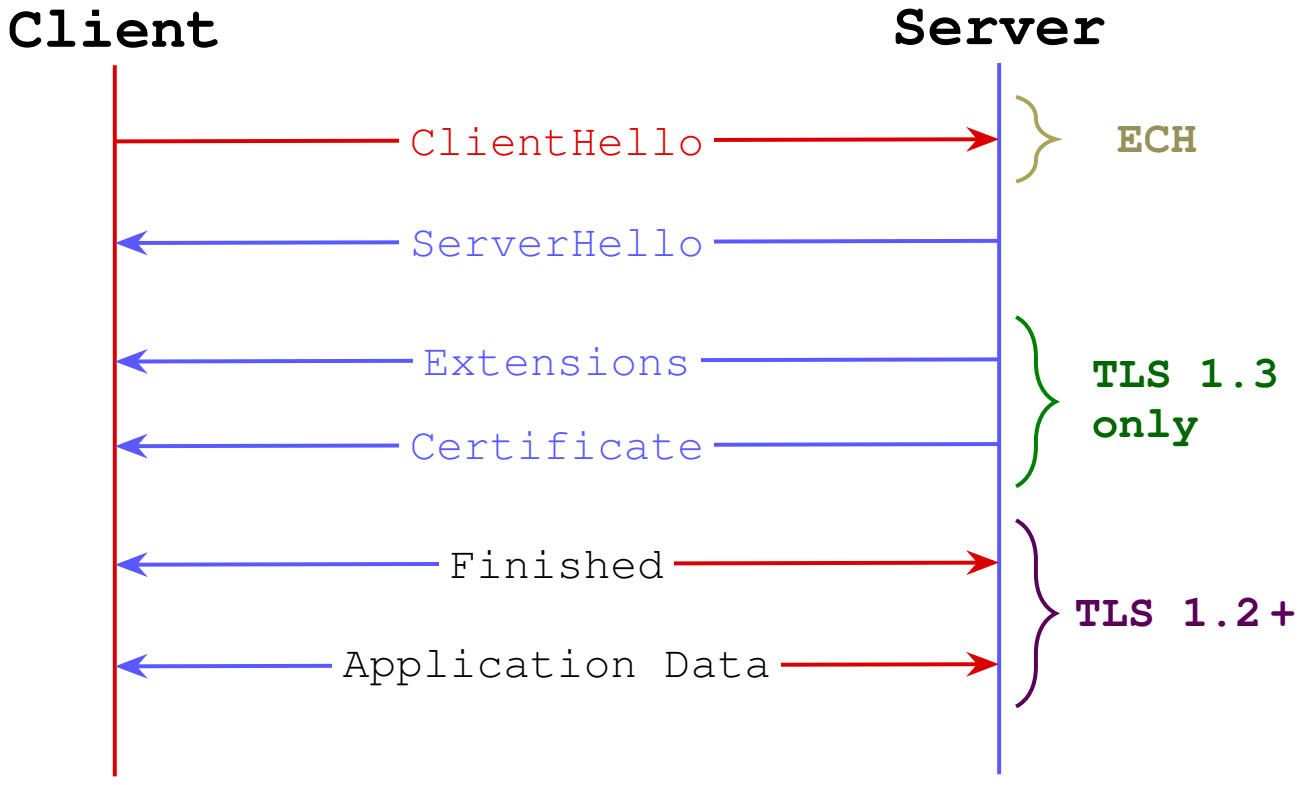

Regardless of the version, a handshake (see Figure~\ref{fig:tls_handshakes}) begins by exchanging two plaintext messages: \textit{Client Hello} and \textit{Server Hello}. The client initiates the session by choosing and sending an array of parameters that will characterise the transmission. The main ones are: \textit{(i)} the proposed protocol version,\footnote{In \ac{tls} 1.2 and earlier version, the  ``protocol version'' field is the actual-used version (i.e., 0x0301, 0x0302, or 0x0303). However, in \ac{tls} 1.3, the value is fixed at 0x0303, while the actual protocol version is indicated in the \texttt{supported\_versions} extension for backward compatibility.} and \textit{(ii)} the list of supported cipher suites, where each tuple defines a key exchange combination, a symmetric-key and a \ac{mac} algorithm to be used during the communication.
The server responds with its \textit{Server Hello}, which contains (among other fields) the following parameters: \textit{(i)} the selected protocol version, following the same backward compatibility rule as the \textit{Client Hello}, and \textit{(ii)} the chosen cipher suite.

After the reception of both \textit{Client} and \textit{Server Hello}, the handshake protocol forks its behaviour depending on the employed \ac{tls} version. On \ac{tls} 1.2 (and older), the parties exchange encrypted fragments that will allow both to calculate a shared secret key. Conversely, \ac{tls} 1.3 starts encrypting all messages right after the transmission of the \textit{Server Hello} (see Figure~\ref{fig:tls_handshakes}), meaning that only involved parties will be able to decrypt and use the received information. In particular, the first message that falls in this category is the \textit{EncryptedExtensions}, which contains extensions that are not required for the derivation of cryptographic material.
With all versions of \ac{tls}, the rest of the handshake is used to share the digital certificate of one or both parties, check if an attack has occurred and assessing whether the communicating entities are still active. If everything is in place, the handshake terminates successfully.
The mentioned digital certificate consists of a signed X.509 file that binds an entity with its public key, allowing the parties to employ public-key encryption~\cite{x509}. While some of its predefined fields are mandatory, such as \textit{notBefore} or \textit{notAfter} to define its validity period, others are optional and can even be introduced from scratch to adapt into custom use cases. 

The increased amount of encrypted information in \ac{tls} 1.3 (with respect to \ac{tls} 1.2 and lower) has both pros and cons. From a security point-of-view, hiding certificate details and of various messages' sizes prevents privacy leaks and the functioning of several packet inspection mechanisms. From a network monitoring perspective, concealing this information hinders the application of anomaly detection techniques, as most of the transmitted content appears as a continuous stream in which individual messages cannot be distinguished.
While the growth of protected information on \ac{tls} 1.3 increases the overall privacy, the content of a  \textit{Client Hello} can still be used to fingerprint an entity and its will to connect to a specific host. To further increase user privacy, on March 2026 IETF published RFC 9849: \ac{ech}~\cite{ech}. \ac{ech} is an extension (only available for \ac{tls} 1.3) that alters the normal behaviour of a \ac{tls} handshake, as it allows the client to encrypt its \textit{Hello} message with the server's public key (fetched via DNS as per RFC 9460~\cite{rfc9460})

\subsection{Contrastive Learning}
\label{sec:background-contrastive}
Contrastive learning is a self-supervised approach that trains an encoder to bring positive pairs closer together in an embedding space and separate them from negative samples~\cite{le-khac2020contrastive}. In our setting, each positive pair consists of two views of the same network flow. By choosing how the two views differ, we specify which variations the encoder should learn to disregard.

Given a mini-batch of $N$ unlabelled samples $\{x_m\}_{m=1}^{N}$, a stochastic augmentation pipeline $\mathcal{A}(\cdot)$ generates a perturbed counterpart of each, yielding $2N$ views. Each original view $x_i$ ($x_{\mathrm{orig}}$) acts as anchor, its augmented counterpart $x_j=\mathcal{A}(x_i)$ ($x_{\mathrm{aug}}$) as positive, and the remaining $2N-2$ views as negatives. This suits C2 detection over TLS~1.3: since $\mathcal{A}(\cdot)$ reproduces the obfuscations the encoder should disregard (Section~\ref{subsubsec:dataAugAlgorithm}), invariance to them is learned from unlabelled traffic.

A base encoder extracts $h_i=G_\theta(x_i)$, which a non-linear projection head $H_\phi(\cdot)$ maps to $z_i=H_\phi(h_i)\in\mathbb{R}^{d}$. Pre-training minimises the InfoNCE (NT-Xent) loss~\cite{oord2018representation} over each positive pair $(i,j)$:
\begin{equation}
\mathcal{L}_{i,j}=-\log\frac{\exp(\mathrm{sim}(z_i,z_j)/\tau)}{\sum_{k=1}^{2N}\mathbf{1}_{[k\neq i]}\exp(\mathrm{sim}(z_i,z_k)/\tau)},
\label{eq:infonce}
\end{equation}
where $\mathrm{sim}(u,v)=\frac{u^{\top}v}{\|u\|\,\|v\|}$ is the cosine similarity, $\mathbf{1}_{[k\neq i]}\in\{0,1\}$ equals $1$ if $k\neq i$, and the temperature $\tau>0$ controls how sharply similar negatives are penalised. Minimising this loss pulls positive pairs together and pushes distinct samples apart, forcing $G_\theta$ to retain features invariant under $\mathcal{A}(\cdot)$.
\section{Threat Model}\label{sec:threat_model}

We assume an attacker who controls both the compromised client and the \ac{c2} server and whose goal is to evade network-layer \ac{ml} detectors while maintaining compliance with the \acs{tls}~1.3 protocol.

\subsection{Attacker Knowledge}
\label{subsec:attacker_knowledge}

We adopt a \emph{strong black-box} adversarial setting where the attacker does not know or access the detector.
However, from \ac{tls}~1.3 specifications, it can infer the behavioural features on which the detector relies, as the only metadata that survive end-to-end encryption.
The attacker knows also that the detector is a passive monitor that cannot decrypt traffic or inspect plaintext handshake fields.\\
This knowledge is sufficient to mount protocol-compliant obfuscation attacks targeting the detector's observable feature space, without requiring any information about the internal model representation.

\subsection{Attacker Capabilities}
\label{subsec:attacker_capabilities}
We assume an attacker who maintains absolute control over the compromised client and the corresponding \ac{c2} server, and therefore over both ends of the connection.
\ac{tls}~1.3 is a standardised protocol that leaves a certain degree of flexibility in the way it can be used, through optional extensions and padding mechanisms.
The attacker exploits this flexibility to reshape the observable communication without breaking cryptographic properties or protocol compliance of \ac{tls}~1.3, trying to hide the actual malicious behaviour to evade network-layer \ac{ml} detectors.
The obfuscations must preserve the \ac{c2} functionality and can only act on what remains observable to the detector.\\
Some handshake fields are mandatory for the session to be established and cannot be freely rewritten: the attacker can only pad, split or chaff them within the limits allowed by the specification. As a consequence, effective evasion may require composing several transformations rather than perturbing a single observable.

In our experiments, we simulate all five attacker capabilities at the \ac{tls}-record level. Each transformation operates on a sequence of record lengths, inter-arrival times and directions, independently of how TCP segments carry the records.
\begin{enumerate}
    \item \textbf{\ac{idr}}: Injects protocol-compliant, non-functional records and decoy bursts to break the original record sequence and shift informative records from their expected positions.
    \item \textbf{\ac{ibr}}: Interleaves records sampled from donor traffic with the records of the \ac{c2} flow.
    \item \textbf{\ac{arr}}: Rescales the intervals between application-data records by factors in $[0.05,12.0]$, producing either compression or added delay, to mask \acp{iat} and break timing-based statistical profiles.
    \item \textbf{\ac{inp}}: Perturbs \ac{tls} record lengths and \acp{iat} to smooth out distinctive \ac{c2} statistical distributions.
    \item \textbf{\ac{hpo}}: A more complex transformation that exploits protocol-compliant record-level and ClientHello padding (e.g., RFC~7685 \cite{rfc7685}), together with handshake-record split/coalescing, \ac{ccs} toggles (i.e., insertion/removal of dummy compatibility-mode \ac{ccs} records), and chaff, to alter the observable size and position of handshake messages.
\end{enumerate}
In the evaluation, these primitives are considered both in isolation and in combination, the latter representing the strongest protocol-compliant adversary (Section~\ref{sec:results}).
\section{Related Work}\label{sec:related}

The information available to a passive observer depends on the \ac{tls} version and the extensions negotiated by the endpoints. We group approaches to encrypted traffic analysis and \ac{c2} detection into three categories according to the information they exploit and whether they require direct interaction with the monitored endpoints.

\begin{table*}[t]
\centering
\caption{Comparison of approaches to encrypted traffic analysis, malware traffic classification and C2 detection}
\label{tab:related_work}
\footnotesize
\setlength{\tabcolsep}{2pt}
\begin{tabular*}{\textwidth}{@{\extracolsep{\fill}}llccccc@{}}
\toprule
Approach & Detection technique & \makecell{TLS 1.3\\evaluated} & \makecell{Training labels\\required} & \makecell{Data\\collection} & \makecell{C2-\\specific} & \makecell{Obfuscation\\evaluated} \\
\midrule
Kanda et al.~\cite{tls_parameter_fingerprinting_variation} & TLS parameter analysis & Yes  & N/A & Passive & Yes & --- \\
Mazloum et al.~\cite{offloading_to_nic} & SmartNIC-based random forest & Yes & Yes & Passive & Yes & No \\
AEGIS-Net~\cite{self_correcting} & Prototype-based label correction & No & Yes & Passive & No & No \\
McGrew and Anderson~\cite{fingerprint1} & Logistic regression on telemetry & No & Yes & Passive & No & No \\
Thomson et al.~\cite{fingerprint2} & TLS and HTTP similarity mapping & --- & N/A & Active & No & No \\
Theofanous et al.~\cite{fingerprinting_the_shadows} & Server fingerprinting  & --- & Yes & Active & Yes & --- \\
C2Miner~\cite{activeprobing1} & Malware-assisted probing & --- & --- & Active & Yes & --- \\
BotScan~\cite{activeprobing2} & Adaptive probing & --- & --- & Active & Yes & --- \\
C-CERT~\cite{10.1145/3678890.3678921} & Certificate size inference & Yes & Yes  & Passive & Yes & No \\
C-BEHAV~\cite{10.1145/3678890.3678921} & Record lengths and directions & Yes  & Yes & Passive & Yes & No \\
Kapustin et al.~\cite{reverse_shell_anomaly} & Reverse shell anomaly detection & ---  & Yes & Passive & Yes & --- \\
Hong et al.~\cite{anomaly1} & Random forest (QUIC) & Yes  & Yes & Passive & Yes & --- \\
Kim and Kim~\cite{anomaly2} & One-class autoencoder & --- & Benign only & Passive & No & No \\
MV-TFNet~\cite{MV-TFNET} & Multi-view channel classification & --- & Yes & Passive & Yes & No \\
Marín et al.~\cite{ml1} & Packet and flow payload analysis & No & Yes & Passive & No & No \\
Wang et al.~\cite{ml2} & CNN on traffic images & No & Yes & Passive & No & No \\
SimSeq~\cite{SimSeq} & Contrastive learning & Yes & Yes & Passive & No & --- \\
SmartDetector~\cite{10964328} & Contrastive learning & --- & Yes & Passive & No & Yes \\
\midrule
\textbf{ARTS (ours)} & Contrastive learning and GMM  & Yes & No & Passive & Yes & Yes \\
\bottomrule
\end{tabular*}
\par\smallskip
\begin{minipage}{\textwidth}
\scriptsize
A dash indicates an unverified property. In the TLS~1.3 column, \emph{Yes} indicates that the evaluation included TLS~1.3 traffic, even in a mixed-version dataset. \emph{No} indicates that the evaluation data excluded TLS~1.3 or that the method relies on features unavailable to a passive observer under TLS~1.3. For training labels, \emph{Yes} denotes supervised training, \emph{Benign only} requires known benign flows, \emph{No} permits unlabelled, potentially contaminated traffic, and N/A indicates that no classifier is trained. The last column indicates whether the study experimentally evaluated deliberate traffic obfuscation.
\end{minipage}
\end{table*}

\subsection{Detection of encrypted \ac{c2} traffic}
\label{subsec:detection_methods}

\paragraph{Handshake fingerprinting and traffic telemetry}
A passive monitor can use visible \ac{tls} handshake parameters to identify patterns associated with \ac{c2} communications. Kanda et~al.~\cite{tls_parameter_fingerprinting_variation} examine how these parameters vary across malware communications. Mazloum et~al.~\cite{offloading_to_nic} deploy a random forest on a SmartNIC to detect \ac{c2} traffic during the handshake. For both \texttt{ClientHello} and \texttt{ServerHello}, the classifier uses the \ac{tls} record length and the number of extensions. Their evaluation includes both \ac{tls}~1.2 and \ac{tls}~1.3 traffic.

Other studies combine handshake information with flow measurements for broader detection tasks. Meng et~al.~\cite{self_correcting} propose AEGIS-Net to correct noisy training labels and detect previously unseen attacks. On the Mal\_TLS2023 dataset, their features include cipher suite information and certificate length. McGrew and Anderson~\cite{fingerprint1} evaluate how \ac{tls} handshake metadata, packet lengths and arrival times, and byte distributions contribute to the identification of threats in encrypted traffic.

The information available for fingerprinting depends on the protocol version and extensions in use. For example, \ac{ech} conceals the destination hostname carried in the inner \texttt{ClientHello}~\cite{ech}.

\paragraph{Active probing}
Active approaches contact a server and analyse its responses to determine whether it hosts malicious infrastructure. Thomson et~al.~\cite{fingerprint2} enrich \ac{tls} server fingerprints with HTTP response headers and map similarities between domains to identify potentially malicious infrastructure. Theofanous et~al.~\cite{fingerprinting_the_shadows} use \ac{tls} server fingerprints, while C2Miner~\cite{activeprobing1} and BotScan~\cite{activeprobing2} seek to identify live \ac{c2} servers associated with IoT botnets. Identifying a server as part of a botnet provides evidence about the endpoint but leaves open whether a particular connection carries \ac{c2} traffic.


\paragraph{Flow-based detection}
Packet and \ac{tls} record lengths, directions and timings remain observable even when \ac{tls}~1.3 and \ac{ech} conceal sensitive handshake fields. Flow-based detectors differ in how they turn these measurements into evidence of malicious activity.

\textit{Detection using hand-crafted features.}
Barradas et~al.~\cite{10.1145/3678890.3678921} derive two complementary indicators from encrypted \ac{tls} traffic. \textit{C-CERT} estimates the size of the server certificate chain from the volume of encrypted handshake data sent by the server. \textit{C-BEHAV} characterises the initial application exchange using the lengths and directions of the first ten application-data records. Kapustin et al.~\cite{reverse_shell_anomaly} train classifiers to detect reverse shells in enterprise traffic. Their analysis identifies client-to-server byte transfers, response times and changes in packet direction as informative TLS features. Hong et~al.~\cite{anomaly1} deploy a random forest on a programmable data plane to detect \ac{c2} traffic over QUIC.

Kim and Kim~\cite{anomaly2} train a one-class autoencoder exclusively on benign traffic and use reconstruction error as an anomaly score. They compare packet-level and flow-level features derived from packet metadata. For each of the two attacks evaluated on CICIoT2023 (browser hijacking and SQL injection), they select the threshold that maximises the F1-score on the corresponding labelled test set.

\textit{Sequence-based representation learning.}
Li et~al.~\cite{MV-TFNET} propose MV-TFNet for \ac{c2} detection. The method groups TCP flows exchanged by the same host and server into a channel and constructs three sequences of flow-level features, one each for upstream, downstream and bidirectional traffic. For each view, a dual-path encoder captures temporal and spectral patterns. MV-TFNet uses class labels to guide data augmentation during contrastive learning and combines the three representations to classify the channel.

Other supervised approaches classify malware traffic directly from byte sequences. Marín et~al.~\cite{ml1} compare two input representations, one based on the payload of an individual packet and the other on the payloads of the packets in a flow. Wang et~al.~\cite{ml2} convert the first 784 bytes of a flow or bidirectional session into a $28\times28$ greyscale image, padding shorter inputs with zeros. Their convolutional neural network performs best on session images that include both protocol headers and payloads. Both studies address general malware traffic classification and require labelled examples. Neither reports separate results for \ac{tls}~1.3 traffic.

Contrastive learning can exploit different views of the same communication to learn representations from unlabelled traffic. SimSeq~\cite{SimSeq}  classifies encrypted TLS traffic under varying network conditions. To this end, it generates alternative views of packet length sequences by simulating retransmissions caused by packet loss. Following contrastive pre-training, SimSeq undergoes supervised fine-tuning, during which the encoder is frozen and only the downstream classifier is trained. Shen et~al.~\cite{10964328} address deliberate traffic obfuscation through SmartDetector, which combines contrastive pre-training with traffic-specific data augmentation. After pre-training, the authors train a supervised classifier on a small set of labelled examples. Their evaluation covers five public datasets but reports no separate results for \ac{tls}~1.3 traffic.

\subsection{Limitations of existing approaches and our contribution}
\label{subsec:positioning}
Table~\ref{tab:related_work} highlights three challenges for encrypted \ac{c2} detection. Encryption reduces handshake visibility, labelled traffic can be difficult to obtain, and deliberate obfuscation can change the patterns on which detectors rely.

\ac{tls}~1.3 and \ac{ech} restrict the information available to passive fingerprinting techniques. Active probing can reveal additional information about a server, but requires direct interaction with it and cannot by itself establish whether a particular flow carries \ac{c2} traffic. Passive detectors can still exploit record lengths, directions and timings. However, the protocol-compliant transformations described in Section~\ref{subsec:attacker_capabilities} can alter these measurements while preserving the underlying communication.

The approaches in Section~\ref{subsec:detection_methods} also differ in when they require labels. MV-TFNet~\cite{MV-TFNET} uses class labels to guide augmentation and classifies channels comprising multiple flows between the same endpoints. One-class detection can reduce the need for labelled malicious examples, but may still require a known benign training set. Kim and Kim~\cite{anomaly2} additionally use labelled test data to select the reconstruction-error threshold that maximises the F1-score for each attack.

The choice of augmentation determines which variations a contrastive encoder is encouraged to tolerate. SimSeq~\cite{SimSeq} models retransmissions caused by packet loss, whereas SmartDetector~\cite{10964328} explicitly addresses deliberate traffic obfuscation. SmartDetector therefore shares a key objective with \ac{ourtool}, but requires labels to train its downstream classifier. Its published results also leave open how well it detects obfuscated traffic specifically under \ac{tls}~1.3.

\ac{ourtool} combines \ac{c2}-aware contrastive learning with unsupervised anomaly detection. It scores each bidirectional flow independently using only the lengths, directions and inter-arrival times of its \ac{tls} records. During pre-training, \ac{ourtool} pairs each flow with a version augmented according to our threat model to encourage similar representations under obfuscation. Assuming that benign flows predominate, \ac{ourtool} fits a two-component Gaussian mixture model to potentially contaminated training data and identifies the component that best represents benign behaviour. Both the encoder and the mixture model are trained without labels. \ac{ourtool} also selects the contrastive temperature and calibrates the decision threshold on unlabelled validation flows.

Section~\ref{sec:methodology} describes the architecture and processing pipeline of \ac{ourtool}.

\begin{figure*}[t]
    \centering
    \includegraphics[width=\textwidth]{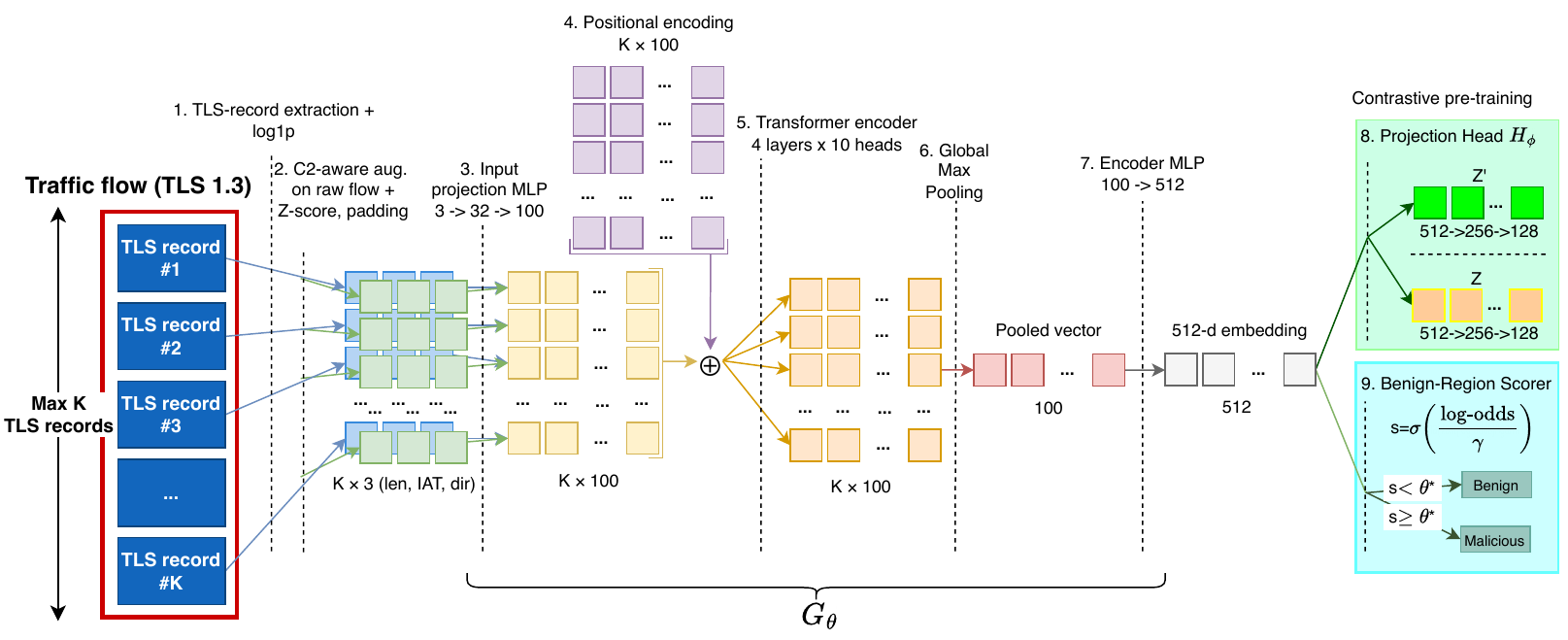}
    \caption{Architecture of \ac{ourtool}. During contrastive pre-training, the original and augmented views of each flow are processed by a shared representation backbone $G_\theta$ (components 3--7), which produces 512-dimensional representations. The Projection Head $H_\phi$ (component 8) maps these representations into a 128-dimensional embedding space for contrastive learning. After pre-training, the Projection Head is discarded and the backbone is frozen. The Benign-Region Scorer (component 9) then uses the resulting flow representations to compute maliciousness scores.}
    \label{fig:model_graph}
    \vspace{-0.5cm}
\end{figure*}
\section{\ac{ourtool} Architecture}\label{sec:methodology}

\ac{ourtool} integrates robustness to \ac{aml} attacks into a two-phase unsupervised detection pipeline. The first phase uses \emph{self-supervised contrastive pre-training} to learn flow representations from unlabelled data. During this phase, the \ac{c2}-Aware Augmentation Pipeline simulates the five protocol-compliant obfuscations described in Section~\ref{subsec:attacker_capabilities}. By encouraging the representation backbone to produce similar representations for original and obfuscated versions of the same flow, pre-training emphasises behavioural patterns that persist under these transformations.

In the second phase, \ac{ourtool} uses the learned representations to fit an anomaly-based decision rule and calibrate its detection threshold. Data standardisation, representation learning, decision-rule fitting, and threshold calibration all use unlabelled traffic.

\subsection{Data representation and model input}
\ac{ourtool} treats each \ac{tls}~1.3 flow as bidirectional. The 4-tuple
\texttt{(srcIP, srcPort, dstIP, dstPort)} and its reverse identify the same flow.
The model uses up to the first $K$ \ac{tls} records in chronological order across both directions.
The observation window $K$ is chosen to cover the handshake and the initial application-data exchange under typical conditions.
When fragmentation causes the handshake to span more records, a large window reduces the risk of truncating the handshake record sequence.

\subsection{\ac{ourtool} architecture and processing pipeline}
The core of \ac{ourtool} is a Transformer-based representation backbone, denoted by $G_\theta$ (components 3--7 of Fig.~\ref{fig:model_graph}), that maps each standardised $K \times 3$ matrix to a fixed-length latent representation of the flow. During contrastive pre-training, the Projection Head (component 8) maps this representation into the embedding space in which the contrastive loss is computed. Once pre-training is complete, the Projection Head is discarded and the backbone is frozen. The Benign-Region Scorer (component 9) then uses the representations produced by the frozen backbone to model benign behaviour and assign a maliciousness score to each flow.

The following descriptions correspond to the numbered components in Fig.~\ref{fig:model_graph}. The dimensions given below refer to the fixed architecture used in the main experiments.

\subsubsection{\textbf{Data pre-processing (component 1)}}
\label{subsubsec:preprocessing}
For each bidirection TLS~1.3 flow, \ac{ourtool} retains at most the first $K$ records. Each record $i$ is represented as $v_i=[l_i,t_i,d_i]$: length $l_i$ (bytes), inter-arrival time $t_i$ from the previous record (seconds, $t_1=0$), and direction $d_i\in\{-1,+1\}$ (server2client or client2server).

Since $l_i$ and $t_i$ are heavy-tailed and span several orders of magnitude, we apply $\mathrm{log1p}(x)=\ln(1+x)$, which compresses their range, limits outlier influence, and is defined for zero values. Both are then standardised using the mean and standard deviation of each log-transformed feature computed over the predominantly benign training pool. The categorical $d_i$ is left unscaled, and shorter sequences are zero-padded (with $d_i=0$) into $x_{\mathrm{orig}}\in\mathbb{R}^{K\times 3}$.

\noindent\textbf{Input:} a raw TLS-record sequence sharing the same 4-tuple.\\
\textbf{Output:} the standardised original view $x_{\mathrm{orig}}\in\mathbb{R}^{K\times 3}$.

\subsubsection{\textbf{C2-Aware Augmentation Pipeline (component 2)}}
\label{subsubsec:dataAugAlgorithm}
During contrastive pre-training, component~2 generates an augmented view of each flow by applying protocol-compliant obfuscations to the same raw TLS-record sequence used by component~1.
The augmented sequence is then standardised and padded following the procedure described in component~1, yielding $x_{\mathrm{aug}}\in\mathbb{R}^{K\times3}$.
Together with the original view $x_{\mathrm{orig}}$, it forms a positive pair for contrastive learning (Section~\ref{sec:background-contrastive}).

The pipeline draws on the five obfuscation techniques described in Section~\ref{subsec:attacker_capabilities}. For each batch, it samples a single activation parameter $a$ that controls both the probability
of applying each operator and the magnitude of the resulting perturbation.

\textbf{Protocol compliance.}
Padding uses the \ac{tls}~1.3 record-padding mechanism and the ClientHello padding extension. Dummy and donor insertions are designed to preserve session validity.
The pipeline preserves immutable records and checks for the TLS \textit{close\_notify} alert to avoid inserting new records after the sender has closed its side of the connection.

\textbf{Augmentation profiles.}
The pipeline defines two alternative augmentation profiles, randomly assigned to each flow with equal probability.
The first, \emph{coordinated augmentation}, models a realistic, structured obfuscation strategy in which transformations of the handshake, timing and TLS record structure are selected jointly rather than independently, reflecting a coherent approach to traffic obfuscation.
The second, \emph{stochastic augmentation}, independently selects which of the five obfuscation operators to activate and applies the selected operators in a predefined order, generating different combinations of perturbations across flows.
Both profiles respect the protocol constraints described above and expose the representation backbone to diverse forms of traffic obfuscation.

\textbf{Input:} the raw variable-length flow (length, \ac{iat}, direction), the standardisation statistics, and the handshake/donor pools.\\
\textbf{Output:} the protocol-compliant standardised augmented view $x_{\text{aug}}\in\mathbb{R}^{K\times3}$.

\subsubsection{\textbf{Input Projection Layer (component 3)}}
Each standardised \ac{tls}-record representation $v_i=[l_i,t_i,d_i]\in\mathbb{R}^3$ of a flow is projected into a 100-dimensional embedding space through a shared two-layer \ac{mlp} ($3\to32\to100$), with a \ac{gelu} activation and a LayerNorm after the first layer to stabilise training. The same layer is applied independently to the original and augmented matrices $x_{\text{orig}},x_{\text{aug}}\in\mathbb{R}^{K\times3}$ .\\
\textbf{Input:} a standardised $K\times3$ traffic flow matrix (one row per \ac{tls} record).\\
\textbf{Output:} a $K\times100$ matrix of \ac{tls}-record embeddings.

\subsubsection{\textbf{Positional Encoding (component 4)}}
We add a 100-dimensional sinusoidal positional encoding to each record embedding to preserve the order of the records in the flow.\\
\textbf{Input:} a $K\times100$ embedding matrix.\\ \textbf{Output:} the same $K\times100$ matrix plus positional information.

\subsubsection{\textbf{Transformer Encoder Layers (component 5)}}
The Transformer encoder comprises four layers, each with ten attention heads, a feed-forward network with 200 hidden units and a dropout rate of $0.1$. Self-attention allows each record to attend to all other records in the observation window, regardless of their distance in the sequence. This helps the encoder capture relationships between records even when an attacker inserts additional records between them.\\
\textbf{Input:} a $K\times100$ embedding matrix.\\ \textbf{Output:} a contextual matrix $\in\mathbb{R}^{K\times100}$.

\subsubsection{\textbf{Global Max Pooling (component 6)}}
Global max pooling takes the maximum value of each of the 100 features across the $K$ records, producing a single vector for the flow.\\
\textbf{Input:} a contextual matrix $\in\mathbb{R}^{K\times100}$.\\ \textbf{Output:} a pooled vector $\in\mathbb{R}^{100}$ summarising the $K$ \ac{tls} records.

\subsubsection{\textbf{Encoder MLP (component 7)}}
The encoder maps the pooled vector to a 512-dimensional flow representation through a fully connected layer ($100\to512$), followed by layer normalisation, ReLU activation and dropout rate of $0.2$.\\
\textbf{Input:} a pooled vector $\in\mathbb{R}^{100}$.\\ \textbf{Output:} a 512-dimensional latent representation.

\subsubsection{\textbf{Projection Head (component 8)}}
During contrastive pre-training, the Projection Head $H_\phi$ maps the latent representations produced by the shared backbone $G_\theta$ into a separate embedding space where the contrastive loss is computed. It consists of a two-layer \ac{mlp} ($512\to256\to128$) with ReLU activation, followed by L2 normalisation.

For each flow $m$ in a mini-batch of $N$ flows, the original and augmented views are processed by the same backbone and projection head. Let $z_m$ and $z'_m$ denote their respective L2-normalised projections. In Fig.~\ref{fig:model_graph}, $Z$ and $Z'$ denote the two sets of projected embeddings, one for the original views and one for the augmented views, respectively. The NT-Xent loss (Eq.~\eqref{eq:infonce}) encourages the embeddings of the two views of the same flow to be similar while separating embeddings of different flows. The contrastive loss is computed on the 128-dimensional projections and used to update both the backbone and the Projection Head. After pre-training, the Projection Head is discarded, and the 512-dimensional representations produced by the backbone are used for anomaly detection. \\
\textbf{Input:} the 512-dimensional latent representations of the original and augmented views.\\
\textbf{Output:} two sets $Z,Z'$ of L2-normalised 128-dimensional embeddings used to compute the NT-Xent loss.

\subsubsection{\textbf{Benign-Region Scorer (component 9)}}
\label{subsubsec:benign_region_scorer}
After contrastive pre-training, the representation backbone $G_\theta$ (components 3--7) is frozen. The Benign-Region Scorer L2-normalises the latent representations produced by $G_\theta$ and fits a two-component \ac{gmm} with diagonal covariance to the training embeddings, without using traffic labels.

Since the mixture components have no predefined class labels, the scorer must identify which component represents benign traffic. Under the assumption that benign flows predominate in the training pool, the global mean of the L2-normalised training embeddings is used as a reference for benign behaviour. The scorer computes the cosine similarity between this global mean and the mean vector (centroid) of each mixture component. The component with the higher similarity is designated as benign, and the other as potentially malicious. We refer to this unsupervised component identification heuristic as \texttt{gmm2\_mean}.

Let $c\in\{\text{ben},\text{mal}\}$ index the benign and potentially malicious mixture components, respectively. Given an L2-normalised flow embedding $\hat h$, let $\ell_c(\hat h)=\log\big(\pi_c\,\mathcal{N}(\hat h\mid\mu_c,\Sigma_c)\big)$ denote the weighted log-density of mixture component $c$, where $\pi_c$, $\mu_c$, and $\Sigma_c$ are its mixture weight, mean vector, and covariance matrix, respectively. The difference between the weighted log-densities of the potentially malicious and benign components corresponds to their posterior log-odds. The scorer maps this difference to a maliciousness score in $[0,1]$:
\begin{equation}
    s(\hat h)=\sigma\!\left(\frac{\ell_{\text{mal}}(\hat h)-\ell_{\text{ben}}(\hat h)}{\gamma}\right)\in[0,1],
    \label{eq:maliciousness-score}
\end{equation}
where $\sigma$ is the logistic sigmoid and $\gamma>0$ is a scaling parameter calibrated on the training log-odds without labels. When $\gamma=1$, the score equals the posterior probability of membership in the potentially malicious component. Scaling controls the saturation of the sigmoid without changing the ordering of the scores. Higher scores indicate stronger association with the potentially malicious component.\\
\textbf{Input:} a 512-dimensional latent representation.\\
\textbf{Output:} a maliciousness score $s(\hat h)\in[0,1]$.

\subsection{Training and detection pipeline}
\label{subsec:2-phase-training}

Algorithm~\ref{alg:training_pipeline} summarises the two training phases of \ac{ourtool}, using an unlabelled training pool $\mathcal{D}_U$ and a disjoint validation pool $\mathcal{D}_V$.

\noindent\textbf{Phase 1: Self-supervised contrastive pre-training.}
After model initialisation (line~\ref{algline:init}), a cyclic sampler selects a subset of the training pool at each epoch (line~\ref{algline:sample}). The original and augmented views are prepared as described in components 1 and 2 (lines~\ref{algline:orig}--\ref{algline:aug}). For each mini-batch, the contrastive loss is computed on the projected embeddings $Z$ and $Z'$ and used to update both $G_\theta$ and $H_\phi$ (lines~\ref{algline:project}--\ref{algline:update}). At the end of pre-training, only the frozen backbone is retained (line~\ref{algline:freeze}).

\noindent\textbf{Phase 2: Unsupervised scorer fitting and threshold calibration.}
The entire training pool is embedded by the frozen backbone and used to fit the Benign-Region Scorer (lines~\ref{algline:embed}--\ref{algline:fit}). The fitted scorer is then applied to the validation pool (line~\ref{algline:validation}). To calibrate the operating threshold without labels, we retain only the validation scores assigned to the inferred benign component, $S_B=\{s_i:s_i<0.5\}$, and compute their $(1-\beta)$ empirical quantile (line~\ref{algline:threshold}):
\begin{equation}
\theta^{\star}=Q_{1-\beta}(S_B),
\label{eq:threshold}
\end{equation}
where $Q_p$ denotes the empirical $p$-quantile and $\beta$ is the target fraction of benign-region scores above the threshold.

\noindent\textbf{Detection.}
At inference, the backbone and scorer returned by Algorithm~\ref{alg:training_pipeline} (line~\ref{algline:return}) assign a maliciousness score $s$ to each incoming flow. A flow is flagged as potentially malicious if $s\geq\theta^{\star}$. The same calibrated threshold is used on unseen test data (Section~\ref{sec:results}).

\begin{algorithm}[ht]
\caption{\ac{ourtool}: label-free training and detection pipeline}
\label{alg:training_pipeline}
{\footnotesize
\begin{algorithmic}[1]
\Require Unlabelled training pool $\mathcal{D}_U$, augmentation $\mathcal{A}(\cdot)$, validation pool $\mathcal{D}_V$, target FPR $\beta$
\Ensure Frozen encoder $G_\theta$, scorer $S$, threshold $\theta^\star$

\Statex $\triangleright$ \textbf{Phase 1: Contrastive pre-training}
\State \label{algline:init} $G_\theta, H_\phi \leftarrow \text{init}()$
\For{$\text{epoch} = 1 \text{ to } N_{pre}$}
    \State \label{algline:sample} $\mathcal{S}_e \leftarrow \text{SampleCyclic}(\mathcal{D}_U)$
    \State \label{algline:orig} $\mathcal{D}_{orig} \leftarrow \text{Standardise}(\mathcal{S}_e)$
    \State \label{algline:aug} $\mathcal{D}_{aug} \leftarrow \text{Standardise}(\mathcal{A}(\mathcal{S}_e))$
    \For{each batch $(\mathcal{B}_{orig}, \mathcal{B}_{aug})$}
        \State \label{algline:project} $Z \leftarrow H_\phi(G_\theta(\mathcal{B}_{orig}))$, $Z' \leftarrow H_\phi(G_\theta(\mathcal{B}_{aug}))$
        \State \label{algline:update} Update $\theta,\phi$ to minimise $\mathcal{L}_{NTXent}(Z,Z',\tau)$
    \EndFor
\EndFor
\State \label{algline:freeze} discard $H_\phi$; freeze $G_\theta$

\Statex $\triangleright$ \textbf{Phase 2: Label-free benign discovery and calibration}
\State \label{algline:embed} $\mathbf{H} \leftarrow \{G_\theta(\text{Standardise}(x)) : x \in \mathcal{D}_U\}$
\State \label{algline:fit} $S \leftarrow \text{FitScorer}(\mathbf{H})$ \Comment{benign component from global mean}
\State \label{algline:validation} $\mathbf{s}_V \leftarrow \{S(G_\theta(\text{Standardise}(x))) : x \in \mathcal{D}_V\}$
\State \label{algline:threshold} $\theta^\star \leftarrow \text{Quantile}_{1-\beta}(\{s\in\mathbf{s}_V : s<0.5\})$
\State \label{algline:return} \Return $G_\theta, S, \theta^\star$
\end{algorithmic}
}
\end{algorithm}
\vspace{-0.5cm}
\section{Experimental Setup}\label{sec:setup}

\subsection{Datasets and data collection}
We evaluate \ac{ourtool} on a large corpus of benign and malicious traffic encrypted with \ac{tls}~1.3. For sources that expose the negotiated protocol version in the \emph{ServerHello} message, we retain only flows for which the server selects \ac{tls}~1.3.

\subsubsection{Data sources and Characterisation}
\label{subsubsec:dataSources}
The protocol-filtered traffic corpus is split into two primary functional categories:
\begin{enumerate}
    \item \textbf{Benign Traffic}: High-diversity legitimate connections that, together with the mixed malicious flows, form the unlabelled training stream used for standardisation statistics and contrastive pre-training:
    \begin{itemize}
        \item \textbf{Tranco}: Standard web browsing sessions generated from top-tier domains \cite{10.1145/3678890.3678921}.
        \item \textbf{Real Dataset}: Authentic internet traffic captured via production access network sensors (BRAS/ONU), mitigating laboratory bias \cite{Jiang2025}.
        \item \textbf{CipherSpectrum}: This dataset contains traffic collected for cryptographic analysis \cite{11023502}. We identify \ac{tls}~1.3 flows by their negotiated cipher suite and combine traffic from all three suites (\texttt{aes-128-gcm}, \texttt{aes-256-gcm} and \texttt{chacha20-poly1305}) to promote cipher-suite invariance.
        \item \textbf{\ac{doh} benign}: Legitimate \ac{doh} sessions from the CIC \texttt{DoHBrW\_2020} dataset, critical for training the model to distinguish transactional queries from stealthy tunnelling \cite{MontazeriShatoori2020DetectionOD}.
    \end{itemize}
    \item \textbf{Malicious Traffic}: Encrypted malicious payloads leveraging cryptographic encapsulation to bypass network visibility:
    \begin{itemize}
        \item \textbf{MetaSploit \ac{c2}}: Synthetic \ac{c2} signalling channels \cite{10.1145/3678890.3678921} produced with the MetaSploit framework.
    \end{itemize}
\end{enumerate}

The corpus used in our experiments comprises $815{,}533$ serialised flows ($75.5\%$ benign, $24.5\%$ malicious)\footnote{The conversion scripts are available in the companion code repository~\cite{ArtsRepo}.}. Flow distributions are detailed in Table \ref{tab:traffic_flows}.

\begin{table}[htbp]
\centering
\caption{Breakdown of the Experimental Dataset}
\label{tab:traffic_flows}
\begin{tabular*}{\linewidth}{@{\extracolsep{\fill}}lr}
\Xhline{1.1pt}
\textbf{Dataset Source} & \textbf{Total Flows} \\
\hline
\multicolumn{2}{c}{\textit{Benign Traffic}} \\
Tranco Top Sites & 224{,}631 \\
\ac{doh} Benign & 253{,}939 \\
CipherSpectrum (Combined Suites) & 123{,}457 \\
RealDataset & 14{,}056 \\
\hline
\textbf{Subtotal Benign} & \textbf{616{,}083} \\
\hline
\multicolumn{2}{c}{\textit{Malicious Traffic}} \\
MetaSploit \ac{c2} & 199{,}450 \\
\hline
\textbf{Subtotal Malicious} & \textbf{199{,}450} \\
\hline
\textbf{TOTAL ALL FLOWS} & \textbf{815{,}533} \\
\Xhline{1.1pt}
\end{tabular*}
\end{table}

\subsubsection{Dataset Splitting}
\label{subsubsec:dataset_splitting}

The $815{,}533$ flows used in the experiments are partitioned into disjoint pools:
\begin{itemize}
    \item \textbf{Test pool:} $10{,}000$ benign and $2{,}000$ MetaSploit flows, only used for final evaluation.
    \item \textbf{Validation pool:} $10{,}000$ benign and $2{,}000$ Metasploit flows, used for unsupervised temperature selection and decision threshold calibration.
    \item \textbf{Training pool:} $596{,}083$ benign and $195{,}450$ Metasploit flows ($791{,}533$ total, $24.7\%$ malicious), used to compute standardisation statistics, perform contrastive pre-training, and fit the \ac{gmm}. The malicious flows in the training pool are selected randomly.
\end{itemize}
We use ground-truth labels to construct the disjoint experimental pools and evaluate detection performance. During contrastive pre-training, \ac{ourtool} draws donors from the entire unlabelled training pool, which we assume is predominantly benign. Standardisation, contrastive pre-training, \ac{gmm} fitting and threshold calibration require no ground-truth labels. For test-time obfuscation, we use the labels to restrict donor selection to benign training flows.

The predominance of benign flows in the training pool satisfies the assumption underlying unsupervised benign-region discovery. Malicious flows are deliberately included to evaluate the ability of \ac{ourtool} to learn from contaminated training data without requiring ground-truth labels. The adopted class distribution represents an experimental configuration and is not intended to reproduce the prevalence of \ac{c2} communications in operational networks.

\subsubsection{Feature extraction via \ac{dpi}}
\label{subsubsec:packetInspection}

Algorithm~\ref{alg:dpi_extraction} describes how raw \ac{pcap} traces are converted into sequences of \ac{tls} records. Each capture is processed independently and in parallel (line~\ref{algline:dpi:parallel}). The parser uses \texttt{tshark} with name resolution disabled, TCP stream and \ac{tls} record reassembly enabled, and the display filter \texttt{tls.record}. For each matching packet, it extracts the timestamp, handshake information, endpoint addresses and ports, and record lengths (lines~\ref{algline:dpi:read}--\ref{algline:dpi:tuple}).

A flow is identified by the 4-tuple of its initial ClientHello. Subsequent packets are matched against the forward or reverse 4-tuple to determine their direction ($d=+1$ for client-to-server and $d=-1$ for server-to-client), while packets unrelated to tracked flows are ignored (lines~\ref{algline:dpi:hello}--\ref{algline:dpi:skip}). The parser marks a flow as \ac{tls}~1.3 when the server advertises version \texttt{0x0304} in the ServerHello. For CipherSpectrum, the protocol version is instead determined from the cipher suite, as described in Section~\ref{subsubsec:dataSources} (line~\ref{algline:dpi:version}).

For each bidirectional flow $f$, the parser maintains a timestamp $t_{\mathrm{last}}[f]$ shared by both directions and initially set to $\bot$. For each \ac{tls} record, it computes the inter-arrival time in seconds relative to the preceding record of the same flow, regardless of direction. The first record of each flow and any subsequent records within the same packet have an inter-arrival time of zero. The parser appends the record length in bytes, the non-negative inter-arrival time and the direction to $f$, then updates $t_{\mathrm{last}}[f]$ with the packet timestamp. At most $K=20$ records per flow are retained (lines~\ref{algline:dpi:records}--\ref{algline:dpi:limit}). Only flows identified as \ac{tls}~1.3 are included in the output $\mathcal{F}_{valid}$ (lines~\ref{algline:dpi:valid}--\ref{algline:dpi:return}). Their record sequences are converted into $K\times3$ input tensors by component~1 (Section~\ref{subsubsec:preprocessing}).

\begin{algorithm}[htbp]
\caption{\ac{dpi} and \ac{tls}-record-level feature extraction.}
\label{alg:dpi_extraction}
{\footnotesize
\begin{algorithmic}[1]
\Require $\mathcal{P}$: raw \ac{pcap} directory; $K$: maximum records per flow; $s$: source identifier
\Ensure $\mathcal{F}_{valid}$: \acs{tls}~1.3 flows
\For{$p\in\mathcal{P}$ \textbf{in parallel}}\label{algline:dpi:parallel}
    \State $\mathcal{F}\leftarrow\emptyset$
    \For{$\rho$ from \texttt{tshark -Y tls.record}$(p)$}\label{algline:dpi:read}
        \State $t\leftarrow\texttt{frame.time\_epoch}(\rho)$; $(h,v)\leftarrow(\texttt{tls.hs.type},\texttt{tls.hs.ext.supp\_version})(\rho)$
        \State \label{algline:dpi:tuple} $(c^{\rightarrow},c^{\leftarrow})\leftarrow(\texttt{srcIP},\texttt{srcPort},\texttt{dstIP},\texttt{dstPort})$ from $\rho$ (IPv4/IPv6), $c^{\leftarrow}=\mathrm{reverse}(c^{\rightarrow})$
        \If{$1\in h$}\label{algline:dpi:hello} \State Open or reuse flow $f$ for $c^{\rightarrow}$ in $\mathcal{F}$; $d\leftarrow+1$
            \State Set $t_{\mathrm{last}}[f]\leftarrow\bot$ only if $f$ is newly created
        \ElsIf{$c^{\rightarrow}\in\mathcal{F}$} \State $f\leftarrow\mathcal{F}[c^{\rightarrow}]$, $d\leftarrow+1$
        \ElsIf{$c^{\leftarrow}\in\mathcal{F}$}
            \State $f\leftarrow\mathcal{F}[c^{\leftarrow}]$, $d\leftarrow-1$
            \If{$(2\in h\wedge\texttt{0x0304}\in v) \vee (s=\texttt{CipherSpectrum})$} \State \label{algline:dpi:version} mark $f$ as \ac{tls}~1.3 \EndIf
        \Else \State \label{algline:dpi:skip} \textbf{continue}
        \EndIf
        \For{$\ell\in\texttt{tls.record.length}(\rho)$ \textbf{while} $\#f<K$}\label{algline:dpi:records}
            \State $\Delta\leftarrow 0$ if $t_{\mathrm{last}}[f]=\bot$, else $\max(0,t-t_{\mathrm{last}}[f])$
            \State Append $(\ell,\mathrm{round}(\Delta,6),d)$ to $f$
            \State $t_{\mathrm{last}}[f]\leftarrow t$
            \If{$\#f=K$} \State \label{algline:dpi:limit} \textbf{break} \EndIf
        \EndFor
    \EndFor
    \State \label{algline:dpi:valid} $\mathcal{F}_{valid}\leftarrow\mathcal{F}_{valid}\cup\{f\in\mathcal{F}: f\ \text{marked \ac{tls}~1.3}\}$
\EndFor
\State \label{algline:dpi:return} \Return $\mathcal{F}_{valid}$
\end{algorithmic}
}
\end{algorithm}

\subsection{Evaluation Scenarios}
\label{subsec:evaluation_scenarios}

We evaluate all detectors under seven scenarios derived from the attacker capabilities described in Section~\ref{subsec:attacker_capabilities}. The first scenario, called "Clean" in the rest of the paper, uses unmodified traffic and serves as a reference for assessing detection performance in the absence of obfuscation. In five additional scenarios, each of the obfuscation techniques (\ac{idr}, \ac{ibr}, \ac{arr}, \ac{inp} and \ac{hpo}) is applied individually to malicious flows. The final scenario, called "Full", combines all five techniques, representing the strongest adversary considered in our threat model. Benign flows remain unchanged across all seven scenarios.

\subsection{Evaluation Metrics}
\label{subsec:evaluation_metrics}
We evaluate detection performance by treating malicious flows as the positive class and benign flows as the negative class. Correct and incorrect predictions are counted as true positives (\acs{tp}), true negatives (\acs{tn}), false positives (\acs{fp}), and false negatives (\acs{fn}). From these counts, we compute the following metrics:
\begin{itemize}
    \item \textbf{Precision:} proportion of flagged flows that are actually malicious.
    \[
    \mathrm{Precision}=\frac{TP}{TP+FP}
    \]
    \item \textbf{Recall (True Positive Rate):} proportion of malicious flows correctly detected.
    \[
    \mathrm{Recall}=\frac{TP}{TP+FN}
    \]
    \item \textbf{F1-score:} harmonic mean of precision and recall, summarising detection performance at a given decision threshold.
    \[
    F_1=2\frac{\mathrm{Precision}\cdot\mathrm{Recall}}
    {\mathrm{Precision}+\mathrm{Recall}}
    \]
    \item \textbf{\ac{fpr}:} proportion of benign flows incorrectly flagged as malicious.
    \[
    \mathrm{FPR}=\frac{FP}{TN+FP}
    \]
    \item \textbf{\ac{fnr}:} proportion of malicious flows missed by the detector, used in particular to assess robustness to traffic obfuscation.
    \[
    \mathrm{FNR}=\frac{FN}{TP+FN}=1-\mathrm{Recall}
    \]
    \item \textbf{ROC-AUC:} area under the receiver operating characteristic curve, which plots recall against \ac{fpr} across decision thresholds. It measures the ability of the detector to rank malicious flows above benign flows independently of the chosen threshold.
\end{itemize}

All detection performance metrics are computed using the ground-truth labels of the held-out test pool. Neither temperature selection nor decision threshold calibration requires access to validation labels.

\begin{table}[t]
\centering
\caption{Reference configuration of \acs{ourtool}, including the network architecture, training and augmentation hyperparameters, scoring model and calibrated decision threshold.}
\label{tab:hyperparameters}
\footnotesize
\setlength{\tabcolsep}{2pt}
\begin{tabular*}{\columnwidth}{@{\extracolsep{\fill}}lll@{}}
\toprule
\textbf{Group} & \textbf{Parameter} & \textbf{Value} \\
\midrule
Input & Observation window $K$ & $20$ records \\
      & Features per record & $3$ \\
\midrule
Backbone & Input \acs{mlp} & $3\to32\to100$ (GELU) \\
         & Positional encoding & Sinusoidal \\
         & Transformer layers & $4$ \\
         & Attention heads & $10$ \\
         & Feed-forward width & $200$ \\
         & Pooling & Global max \\
         & Encoder \acs{mlp} & $100\to512$ (ReLU) \\
         & Transformer dropout & $0.1$ \\
         & Encoder \acs{mlp} dropout & $0.2$ \\
Projection & Projection head & $512\to256\to128$ (ReLU) \\
\midrule
Training & Optimiser & Adam \\
         & Learning rate & $10^{-3}$ \\
         & Mini-batch size & $256$ flows \\
         & Flows processed per epoch & $12{,}288$ of $12{,}500$ \\
         & Max.\ epochs / patience & $150$ / $10$ epochs \\
         & Temperature $\tau$ & $0.15$ \\
\midrule
Augmentation & Activation $a$ & $[0.75,1.00]$ \\
         & \acs{idr} $q$ / \acs{inp} $p$ / \acs{ibr} $p_b$ & $0.45$ / $0.75$ / $0.45$ \\
         & \acs{arr} factor & $[0.05,12]$ \\
         & \acs{hpo} multiplier $v$ & $1$ \\
         & Intensity multiplier $\lambda$ & $1$ \\
\midrule
Scoring & \acs{gmm} components & $2$ \\
        & Covariance type & Diagonal \\
        & Covariance regularisation & $10^{-4}$ \\
        & Log-odds scaling $\gamma$ & $693.6272$ \\
\midrule
Calibration & Method & Benign-region quantile \\
            & Benign-region exceedance rate $\beta$ & $0.01$ \\
            & Decision threshold $\theta^\star$ & $0.214624$ \\
\bottomrule
\end{tabular*}
\end{table}

\subsection{Training Augmentation and Temperature Selection}
\label{subsec:calibration}

\subsubsection{Augmentation during contrastive pre-training}
\label{subsubsec:integration_training}
At the beginning of each epoch, we partition the sampled flows into mini-batches and independently draw an activation parameter $a\sim\mathcal{U}(0.75,1.00)$ for each mini-batch. All flows within the same mini-batch share the same activation parameter, which controls both the probability of applying each operator and the magnitude of the resulting perturbations (Section~\ref{subsubsec:dataAugAlgorithm}). We then generate the original and augmented views of all sampled flows, irrespective of their traffic class, and standardise both views using the same training-pool statistics. The mini-batch composition is preserved throughout the epoch.

\begin{table*}[t]
\centering
\caption{F1-scores of the decision tree (DTC) and random forest (RF) variants of \textit{C-CERT} and \textit{C-BEHAV}. \textit{Clean} denotes unmodified traffic and \textit{Full} combines all five obfuscation techniques.}
\label{tab:barradas_baselines}
\begin{tabular}{lccccccc}
\Xhline{1.1pt}
\textbf{Detector} & \textbf{Clean} & \textbf{IDR} & \textbf{ARR} & \textbf{INP} & \textbf{IBR} & \textbf{HPO} & \textbf{Full} \\
\hline
\textit{C-CERT}, \ac{dtc}          & 0.5262 & 0.5262 & 0.5262 & 0.5262 & 0.5262 & 0.1548 & 0.1642 \\
\textit{C-CERT}, \ac{rf}           & 0.8626 & 0.8626 & 0.8626 & 0.8626 & 0.8626 & 0.2759 & 0.2899 \\
\textit{C-BEHAV}, \ac{dtc}         & 1.0000 & 0.9421 & 1.0000 & 0.5024 & 0.9608 & 0.4424 & 0.1966 \\
\textit{C-BEHAV}, \ac{rf}          & 1.0000 & 0.8923 & 1.0000 & 1.0000 & 0.8923 & 0.4038 & 0.3158 \\
\Xhline{1.1pt}
\end{tabular}
\end{table*}

\subsubsection{Unsupervised selection of the contrastive temperature}
\label{subsubsec:hyperparams_calibration}
The NT-Xent temperature $\tau$ controls how strongly the loss penalises similar negative pairs (Section~\ref{sec:background-contrastive}). We select $\tau$ without using validation labels by measuring how closely the encoder maps two views of the same flow relative to views of other flows.

For each candidate $\tau\in\mathcal{T}=\{0.01,0.02,0.15,3,10\}$, we retrain the encoder. Let $\mathcal{B}_i$ denote the set of flow indices in the validation batch containing flow $i$, with $B=|\mathcal{B}_i|>1$. We pair each original flow $x_i$ with a view $x'_i$ generated by the pre-training augmentation pipeline. Let $\hat h_i$ and $\hat h'_i$ denote the L2-normalised encoder embeddings of the original and augmented views, respectively. We rescale the cosine similarity defined in Section~\ref{sec:background-contrastive} to $[0,1]$ as $\rho(\cdot,\cdot)=(1+\mathrm{sim}(\cdot,\cdot))/2$.

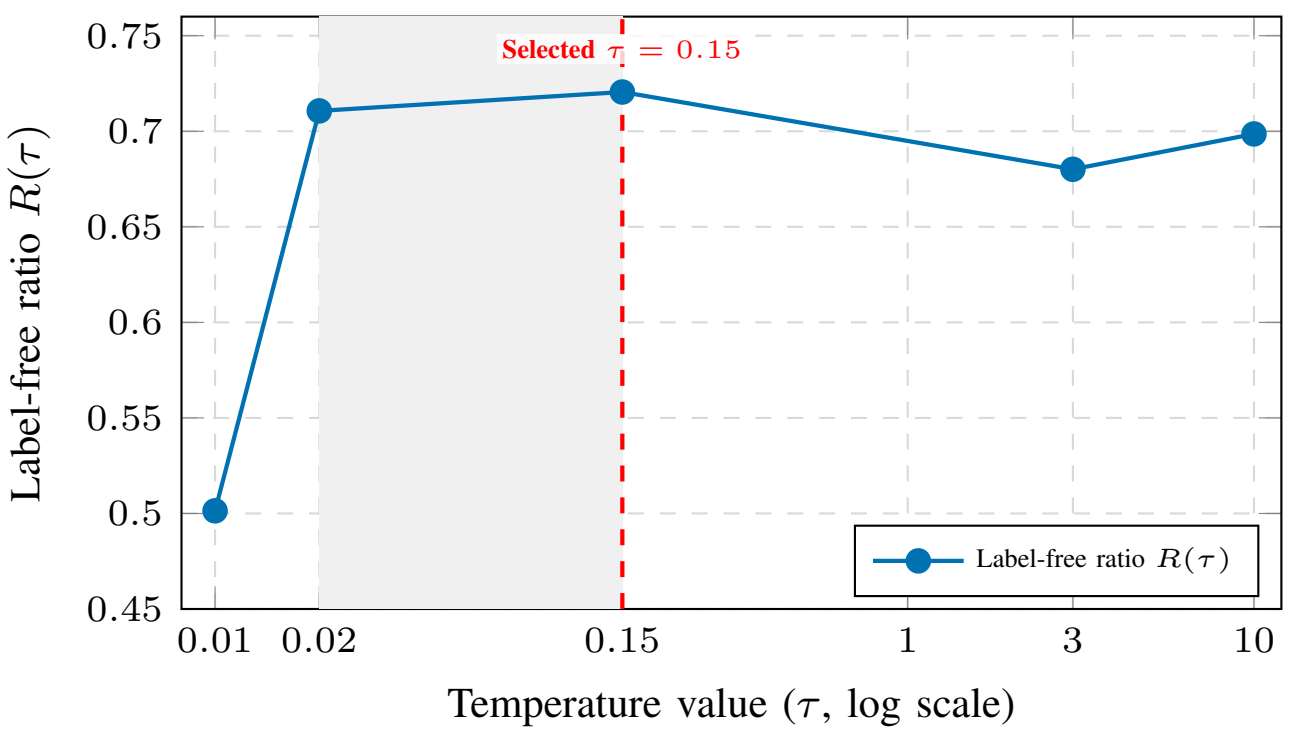
\begin{figure}[t]
\centering
\pgfplotsset{log ticks with fixed point}
\begin{tikzpicture}
\begin{axis}[
width=\columnwidth,
height=5.5cm,
xlabel={\footnotesize Temperature value ($\tau$, log scale)},
ylabel={\footnotesize Label-free ratio $R(\tau)$},
xmode=log,
xmin=0.008, xmax=12,
ymin=0.45, ymax=0.76,
xtick={0.01, 0.02, 0.15, 1, 3, 10},
ytick={0.45, 0.50, 0.55, 0.60, 0.65, 0.70, 0.75},
tick label style={font=\scriptsize},
legend style={font=\tiny, at={(0.98,0.02)}, anchor=south east, cells={anchor=west}},
ymajorgrids=true,
xmajorgrids=true,
grid style={dashed, gray!30},
]

\addplot [fill=gray!12, draw=none, forget plot] coordinates {
(0.02,0.45) (0.15,0.45) (0.15,0.76) (0.02,0.76)
} \closedcycle;

\addplot[color=cb_blue, mark=*, thick] coordinates {
(0.01,0.501379)
(0.02,0.710660)
(0.15,0.720541)
(3,0.680104)
(10.0,0.698600)
};
\addlegendentry{Label-free ratio $R(\tau)$}

\draw[red, dashed, thick] (axis cs:0.15, 0.45) -- (axis cs:0.15, 0.76);
\node[red, anchor=south, font=\tiny\bfseries, fill=white, fill opacity=0.8, text opacity=1, inner sep=1pt] at (axis cs:0.15, 0.735) {Selected $\tau=0.15$};
\end{axis}
\end{tikzpicture}
\caption{Contrastive ratio $R(\tau)$ on unlabelled validation flows. The shaded band spans the two highest-scoring candidates. The dashed line marks the selected temperature ($\tau=0.15$).}
\label{fig:temp_sensitivity_global}
\end{figure}

For each original embedding $\hat h_i$, we compute its mean similarity to both views of the other $B-1$ flows in the same batch:
\[
\bar{\rho}_{i}(\hat h_i)=\frac{1}{2(B-1)}
\sum_{j\in\mathcal{B}_i\setminus\{i\}}
\bigl[\rho(\hat h_i,\hat h_j)+\rho(\hat h_i,\hat h'_j)\bigr].
\]
We compute $\bar{\rho}_{i}(\hat h'_i)$ analogously for the augmented view.
We compute the following ratio for each pair and average it over all $N_{\mathrm{val}}$ validation flows, using the negatives from each flow's own batch:
\[
R(\tau)=\frac{1}{N_{\mathrm{val}}}\sum_{i=1}^{N_{\mathrm{val}}}
\frac{\rho(\hat h_i,\hat h'_i)}
{\bar{\rho}_{i}(\hat h_i)+\bar{\rho}_{i}(\hat h'_i)}.
\]
Higher values indicate greater similarity between paired views relative to other flows. We select the candidate that maximises $R(\tau)$. As shown in Fig.~\ref{fig:temp_sensitivity_global}, $\tau=0.15$ yields the highest ratio ($0.7205$), followed by $\tau=0.02$ ($0.7107$).

\subsection{Model Configuration and Inference}
\label{subsec:model_configuration}

\subsubsection{Training configuration}
\label{subsubsec:training}
Table~\ref{tab:hyperparameters} summarises the reference configuration of \ac{ourtool} used in the main experiments. Training follows the two phases of Algorithm~\ref{alg:training_pipeline}.

\noindent\textbf{Phase~1: Contrastive pre-training.}
At each epoch, the cyclic sampler selects $12{,}500$ flows from the training pool, of which $12{,}288$ are processed in $48$ complete mini-batches of $256$ flows each. We generate the original and augmented views in parallel on the CPU and transfer them to the GPU. We minimise the symmetric NT-Xent loss with temperature $\tau=0.15$ using the Adam optimiser, a learning rate of $10^{-3}$ and mixed-precision training. Training runs for up to $150$ epochs and stops early if the average contrastive loss fails to improve for $10$ consecutive epochs. We restore the weights that yielded the lowest average loss.

\noindent\textbf{Phase~2: Scorer fitting and threshold calibration.}
We freeze the representation backbone and use it to embed all $791{,}533$ training flows. We then fit the two-component diagonal \ac{gmm} to the L2-normalised embeddings and calibrate the decision threshold on the validation pool according to Eq.~\eqref{eq:threshold}.

The scorer assigns $10{,}085$ of the $12{,}000$ validation flows to the inferred benign component. With $\beta=0.01$, the $99$th percentile of the scores within this component yields $\theta^\star=0.214624$. At this threshold, \ac{ourtool} flags $16.80\%$ of all validation flows as potentially malicious.

\subsubsection{Inference and \acs{c2} detection}
\label{subsec:inference_pipeline}

\begin{figure}[h]
    \centering
    \includegraphics[width=0.9\linewidth]{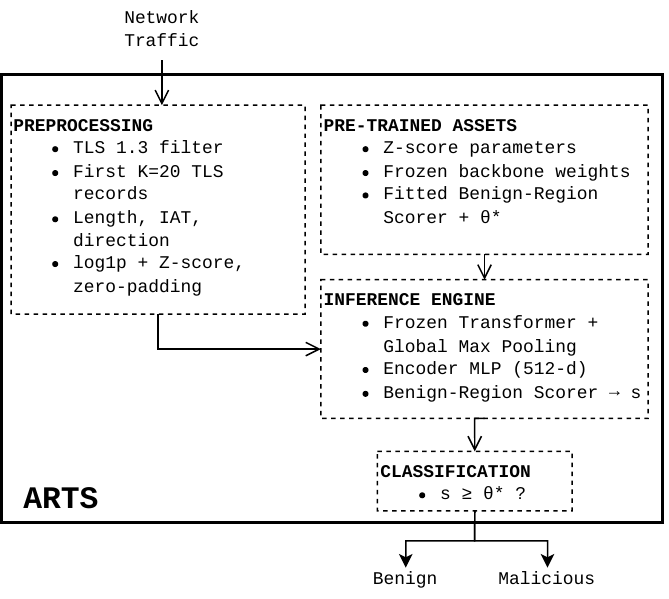}
    \caption{Inference workflow of \ac{ourtool}. Incoming \ac{tls}~1.3 flows are preprocessed and mapped to latent representations by the frozen backbone. The fitted Benign-Region Scorer assigns a maliciousness score $s$ to each flow, which is compared with the previously calibrated threshold $\theta^\star$ to determine its classification.}
    \label{fig:ToolGraph}
    \vspace{-0.5cm}
\end{figure}

Figure~\ref{fig:ToolGraph} illustrates the inference workflow of \ac{ourtool}.\footnote{The implementation is available in the companion repository~\cite{ArtsRepo}.} At deployment, the detector requires only the training-pool standardisation statistics, the frozen backbone $G_\theta$ and the fitted Benign-Region Scorer with its calibrated threshold $\theta^\star$.

We convert each incoming \ac{tls}~1.3 flow into a $K\times3$ tensor as described in Section~\ref{subsubsec:preprocessing}. The backbone maps this tensor to a $512$-dimensional representation. The scorer L2-normalises the representation and computes the maliciousness score $s$ using Eq.~\eqref{eq:maliciousness-score}. A flow is flagged as potentially malicious if $s\geq\theta^\star$. We use the same detector and threshold across all seven test scenarios without retraining, recalibration or traffic decryption.

\section{Experimental Results}\label{sec:results}

We assess how protocol-compliant obfuscation affects the ability of \ac{ourtool} to detect \ac{c2} traffic. Using the held-out test pool, we compare \ac{ourtool} with the two flow-based detectors proposed by Barradas~et~al.~\cite{10.1145/3678890.3678921} on unmodified traffic and under six obfuscation scenarios. We use the same test pool to assess sensitivity to obfuscation intensity. We then examine the label-free decision rule on the validation pool and return to the test pool for an ablation study of the individual components.

\subsection{Evaluation of the Barradas baselines under obfuscation}
\label{subsec:baseline_models_results}

We examine how protocol-compliant obfuscation affects the two flow-based detectors proposed by Barradas~et~al.~\cite{10.1145/3678890.3678921}, \textit{C-CERT} and \textit{C-BEHAV}. We retain the original training noise and classifier families and adapt the input pipeline and data partitioning to the experimental setup described in Section~\ref{sec:setup}. We train all four classifiers on the same labelled flows and evaluate them on the same held-out test pool.

Table~\ref{tab:barradas_baselines} reports the F1-scores of the four baseline classifiers across the seven scenarios defined in Section~\ref{subsec:evaluation_scenarios}. \textit{C-CERT} relies on a single estimate of the server certificate size. Both variants retain their clean-traffic F1-scores under \ac{idr}, \ac{arr}, \ac{inp} and \ac{ibr} ($0.5262$ for \ac{dtc} and $0.8626$ for \ac{rf}). On clean traffic, both detect all malicious flows, but the higher false positive rate of \ac{dtc} ($36.02\%$ versus $6.37\%$ for \ac{rf}) accounts for the gap in F1-score. Under handshake morphing (\ac{hpo}), recall falls to $0.2350$ and $0.2110$, respectively, and both variants record their lowest F1-scores ($0.1548$ and $0.2759$).

The original \textit{C-BEHAV} uses the lengths and directions of the first ten application-data records~\cite{10.1145/3678890.3678921}. Our implementation uses the first ten \ac{tls} records exchanged in either direction, including handshake records, without filtering by record type. Both variants achieve an F1-score of $1.0000$ on clean traffic and under \ac{arr}. Their performance differs most under \ac{inp}, where the F1-score of \ac{dtc} falls to $0.5024$ while that of \ac{rf} remains at $1.0000$. Under \ac{hpo}, the F1-scores drop to $0.4424$ for \ac{dtc} and $0.4038$ for \ac{rf}. Combining all five techniques reduces these scores to $0.1966$ and $0.3158$, respectively.

These results show that high detection performance on clean traffic does not guarantee robustness to obfuscation. Both detectors are particularly sensitive to handshake morphing, regardless of the classifier used. When all five techniques are combined, both detectors suffer substantial drops in F1-score relative to their performance on clean traffic.

\subsection{\ac{ourtool}: intrinsic performance and robustness}
\label{subsec:arts_robustnessfil}

We evaluate \ac{ourtool} on a held-out test pool of $10{,}000$ benign and $2{,}000$ MetaSploit flows. As shown in Table~\ref{tab:networkanalizer_isolated}, the mean F1-score of \ac{ourtool} decreases from $0.9734$ on clean traffic to $0.9726$ when all five obfuscation techniques are combined. Across the seven scenarios, the mean F1-score varies by $0.31$ percentage points, reaching its highest value ($0.9757$) under \ac{ibr}. Combined obfuscation yields the lowest mean ROC-\acs{auc} ($0.9970$) and the highest mean \ac{fnr} ($2.52\%$). These results indicate that \ac{ourtool} remains robust to the protocol-compliant obfuscation techniques tested, both individually and in combination.

\begin{table}[t!]
\centering
\caption{Detection performance of \acs{ourtool} on the held-out test pool. Values are the mean $\pm$ standard deviation across three runs. \textit{Clean} denotes unmodified traffic and \textit{Full} combines all five obfuscation techniques. The \acs{fnr} is the fraction of malicious flows that \acs{ourtool} classifies as benign.}
\label{tab:networkanalizer_isolated}
\footnotesize
\setlength{\tabcolsep}{2pt}
\begin{tabular*}{\columnwidth}{@{\extracolsep{\fill}}lccc@{}}
\Xhline{1.1pt}
\textbf{Scenario} & \textbf{F1-score} & \textbf{ROC-\acs{auc}} & \textbf{\acs{fnr}} \\
\hline
Clean & $0.9734\pm0.0025$& $0.9991\pm0.0008$& $0.0237\pm0.0050$\\
\acs{idr} & $0.9750\pm0.0027$& $0.9991\pm0.0008$& $0.0205\pm0.0049$\\
\acs{arr} & $0.9729\pm0.0033$& $0.9986\pm0.0013$& $0.0247\pm0.0074$\\
\acs{inp} & $0.9755\pm0.0026$& $0.9991\pm0.0007$& $0.0197\pm0.0019$\\
\acs{ibr} & $0.9757\pm0.0030$& $0.9991\pm0.0009$& $0.0192\pm0.0053$\\
\acs{hpo} & $0.9739\pm0.0033$& $0.9986\pm0.0010$& $0.0227\pm0.0044$\\
Full & $0.9726\pm0.0046$& $0.9970\pm0.0014$& $0.0252\pm0.0059$\\
\Xhline{1.1pt}
\end{tabular*}
\end{table}

\subsection{Sensitivity to Obfuscation Intensity}
\label{subsubsec:sensitivityAnalysis}

In the previous test scenario, each obfuscation technique uses a fixed configuration. To assess how changes in obfuscation frequency and intensity affect detection, we vary one parameter at a time on the held-out test pool, keeping the others at their default values. We keep the trained encoder, fitted scorer and decision threshold fixed throughout. The threshold is calibrated on the validation pool with $\beta=0.01$ (Eq.~\eqref{eq:threshold}). We use the sensitivity results only to evaluate robustness.

Table~\ref{tab:sensitivity} lists the values tested alongside the settings used during training. The activation parameter $a$ controls both how often each technique is applied and the magnitude of the resulting perturbation. The probabilities $q$, $p$ and $p_b$ govern dummy insertion (\acs{idr}), noise injection (\acs{inp}) and donor insertion (\acs{ibr}), respectively. The \acs{arr} factor limits the increase in inter-arrival times, while the multiplier $v$ scales the default \acs{hpo} probabilities.

\begin{table}[htbp]
\centering
\caption{Sensitivity of \acs{ourtool} to obfuscation on the held-out test pool. Each row reports the minimum and maximum F1-scores observed when varying only the indicated parameter.}
\label{tab:sensitivity}
\footnotesize
\setlength{\tabcolsep}{1.5pt}
\begin{tabular*}{\columnwidth}{@{\extracolsep{\fill}}lccc@{}}
\toprule
\textbf{Parameter} & \shortstack{\textbf{Evaluated}\\\textbf{range}} & \shortstack{\textbf{Training}\\\textbf{setting}} & \textbf{F1-score range} \\
\midrule
Activation $a$ & $[0.05,1]$ & $[0.75,1]$ & $[0.9770,0.9790]$ \\
\acs{idr} $q$ & $[0,1]$ & $0.45$ & $[0.9775,0.9793]$ \\
\acs{inp} $p$ & $[0,1]$ & $0.75$ & $[0.9767,0.9793]$ \\
\acs{ibr} $p_b$ & $[0,1]$ & $0.45$ & $[0.9767,0.9821]$ \\
\acs{arr} max.\ factor & $[1,15]$ & $12$ & $[0.9744,0.9770]$ \\
\acs{hpo} multiplier $v$ & $[0,1]$ & $1$ (default) & $[0.9775,0.9795]$ \\
\bottomrule
\end{tabular*}\par
\end{table}

The F1-score remains stable across all six parameter sweeps, ranging from $0.9744$ to $0.9821$ overall (a spread of $0.77$ percentage points). The widest range within a single sweep occurs for the donor insertion probability $p_b$ ($0.54$ percentage points). For each of the other five parameters, the spread is at most $0.26$ percentage points.

\begin{table*}[ht]
\centering
\caption{F1-scores on the held-out test pool. Each cell reports the mean and, below it, the standard deviation across three runs. \textit{Clean} denotes unmodified traffic and \textit{Full} combines all five obfuscation techniques.}
\label{tab:ablation_f1}
\footnotesize
\begin{tabular*}{\textwidth}{@{\extracolsep{\fill}}lccccccc@{}}
\Xhline{1.1pt}
\textbf{Variant} & \textbf{Clean} & \textbf{IDR} & \textbf{ARR} & \textbf{INP} & \textbf{IBR} & \textbf{HPO} & \textbf{Full} \\
\hline
\ac{ourtool} Full & 0.9734 & 0.9750 & 0.9729 & 0.9755 & 0.9757 & 0.9739 & 0.9726 \\
 & $\pm 0.0025$ & $\pm 0.0027$ & $\pm 0.0033$ & $\pm 0.0026$ & $\pm 0.0030$ & $\pm 0.0033$ & $\pm 0.0046$ \\[2pt]
w/o Contrastive & 0.0117 & 0.2734 & 0.0117 & 0.0117 & 0.2303 & 0.0188 & 0.3669 \\
 & $\pm 0.0024$ & $\pm 0.0987$ & $\pm 0.0024$ & $\pm 0.0024$ & $\pm 0.0338$ & $\pm 0.0084$ & $\pm 0.0818$ \\[2pt]
w/o Transformer & 0.9400 & 0.9400 & 0.9267 & 0.9392 & 0.8756 & 0.8252 & 0.4546 \\
 & $\pm 0.0423$ & $\pm 0.0423$ & $\pm 0.0552$ & $\pm 0.0432$ & $\pm 0.0535$ & $\pm 0.1414$ & $\pm 0.1470$ \\[2pt]
w/o C2-Aware, HPO and Data-Zone & 0.3774 & 0.2382 & 0.3432 & 0.4667 & 0.2369 & 0.3591 & 0.1664 \\
 & $\pm 0.2357$ & $\pm 0.0716$ & $\pm 0.1216$ & $\pm 0.0947$ & $\pm 0.0399$ & $\pm 0.1631$ & $\pm 0.1536$ \\[2pt]
w/o Data-Zone Augmentation & 0.0493 & 0.1262 & 0.0962 & 0.1553 & 0.1771 & 0.0488 & 0.2006 \\
 & $\pm 0.0064$ & $\pm 0.1412$ & $\pm 0.0288$ & $\pm 0.1611$ & $\pm 0.0757$ & $\pm 0.0063$ & $\pm 0.1363$ \\[2pt]
w/o Handshake Morphing & 0.3563 & 0.3568 & 0.3546 & 0.3565 & 0.3567 & 0.3071 & 0.2820 \\
 & $\pm 0.4369$ & $\pm 0.4363$ & $\pm 0.4345$ & $\pm 0.4369$ & $\pm 0.4364$ & $\pm 0.1239$ & $\pm 0.0731$ \\[2pt]
w/o GMM Region (Centroid) & 0.0000 & 0.0000 & 0.0000 & 0.0000 & 0.0000 & 0.0000 & 0.0000 \\
 & $\pm 0.0000$ & $\pm 0.0000$ & $\pm 0.0000$ & $\pm 0.0000$ & $\pm 0.0000$ & $\pm 0.0000$ & $\pm 0.0000$ \\[2pt]
w/o GMM Region (1-comp. Gaussian) & 0.0000 & 0.0000 & 0.0000 & 0.0000 & 0.0000 & 0.0000 & 0.0003 \\
 & $\pm 0.0000$ & $\pm 0.0000$ & $\pm 0.0000$ & $\pm 0.0000$ & $\pm 0.0000$ & $\pm 0.0000$ & $\pm 0.0004$ \\[2pt]
\Xhline{1.1pt}
\end{tabular*}%
\end{table*}

\subsection{Ablation Study}
\label{subsec:ablation_study}

We compare the complete detector (\textit{\ac{ourtool} Full}) with seven variants to assess how contrastive pre-training, the Transformer, traffic augmentation and the scoring model contribute to detection performance. Each variant changes one aspect of the detector while retaining the same data splits and all applicable hyperparameters.

\begin{enumerate}
    \item \textbf{w/o Contrastive.} We fit the two-component \ac{gmm} to embeddings produced by a randomly initialised encoder to assess how well the scorer performs without contrastive pre-training.
    \item \textbf{w/o Transformer.} We remove the four-layer Transformer and positional encoding, passing the projected record features directly to global max pooling. This tests the contribution of interactions between records before pooling.
    \item \textbf{w/o C2-Aware, HPO and Data-Zone Augmentation.} We replace all domain-specific augmentations with Gaussian jitter to assess whether generic perturbations provide comparable robustness.
    \item \textbf{w/o Data-Zone Augmentation.} We retain only \acs{hpo} during pre-training to isolate the contribution of \acs{idr}, \acs{arr}, \acs{inp} and \acs{ibr}.
    \item \textbf{w/o Handshake Morphing.} We omit \acs{hpo} during pre-training and retain all four data-zone perturbations to isolate the contribution of handshake morphing.
    \item \textbf{w/o GMM Region (Global Centroid).} We replace the mixture model with the cosine distance from the global centroid of the training embeddings. We retain the score orientation prescribed by \texttt{gmm2\_mean} and calibrate the threshold using all validation scores. This tests whether a single reference point suffices to characterise benign traffic.
    \item \textbf{w/o GMM Region (1-component Gaussian).} We fit a single Gaussian with diagonal covariance to the same training embeddings to assess the benefit of modelling two distinct components.
\end{enumerate}

\begin{figure}[htbp]
\centering
\begin{tikzpicture}
\begin{axis}[
    ybar=1.2pt,
    bar width=10pt,
    scale only axis,
    width=0.82\columnwidth,
    height=4.5cm,
    ymin=0, ymax=1.25,
    ylabel={Score / Rate $[0.0 - 1.0]$},
    ylabel style={font=\footnotesize\bfseries},
    symbolic x coords={
        {ARTS Full},
        {w/o Contrastive},
        {w/o Transformer},
        {w/o C2-HPO-Zone},
        {w/o Data-Zone},
        {w/o HS Morphing},
        {w/o GMM (Centroid)},
        {w/o GMM (1-comp.)}
    },
    xtick=data,
    xticklabel style={font=\footnotesize, rotate=45, anchor=east},
    ytick={0, 0.2, 0.4, 0.6, 0.8, 1.0},
    yticklabel style={font=\scriptsize},
    ymajorgrids=true,
    grid style={dashed, gray!40},
    enlarge x limits=0.05,
    legend style={
        at={(0.5,1.03)},
        anchor=south,
        legend columns=2,
        font=\tiny,
        draw=gray!60
    },
    visualization depends on={value \thisrow{sd} \as \barsd},
    nodes near coords,
    nodes near coords style={
        font=\tiny,
        rotate=90,
        anchor=west,
        xshift={2pt+\barsd*\pgfkeysvalueof{/pgfplots/height}/\pgfkeysvalueof{/pgfplots/ymax}},
        /pgf/number format/fixed,
        /pgf/number format/fixed zerofill,
        /pgf/number format/precision=3
    }
]

\addplot[
    pattern=crosshatch,
    pattern color=cb_blue,
    draw=cb_blue,
    error bars/.cd, y dir=both, y explicit
] table[x=config,y=mean,y error=sd] {
    config mean sd
    {ARTS Full}            0.974281  0.003103
    {w/o Contrastive}      0.152103  0.034971
    {w/o Transformer}      0.826858  0.079686
    {w/o C2-HPO-Zone}      0.301760  0.041732
    {w/o Data-Zone}        0.134047  0.082520
    {w/o HS Morphing}      0.335618  0.323484
    {w/o GMM (Centroid)}   0.000000  0.000000
    {w/o GMM (1-comp.)}    0.000053  0.000074
};
\addlegendentry{F1-score}

\addplot[
    pattern=north east lines,
    pattern color=cb_aquamarine,
    draw=cb_aquamarine,
    error bars/.cd, y dir=both, y explicit
] table[x=config,y=mean,y error=sd] {
    config mean sd
    {ARTS Full}            0.021972  0.004771
    {w/o Contrastive}      0.732167  0.044686
    {w/o Transformer}      0.183222  0.053247
    {w/o C2-HPO-Zone}      0.467639  0.076792
    {w/o Data-Zone}        0.687889  0.224514
    {w/o HS Morphing}      0.590389  0.249460
    {w/o GMM (Centroid)}   1.000000  0.000000
    {w/o GMM (1-comp.)}    0.999972  0.000039
};
\addlegendentry{FNR}
\end{axis}
\end{tikzpicture}
\caption{Ablation study. For each run, we average the F1-score and FNR over the six obfuscation scenarios. Bars show the mean of these averages across three runs, and error bars show their standard deviation.}
\label{fig:ablation_phase4}
\end{figure}
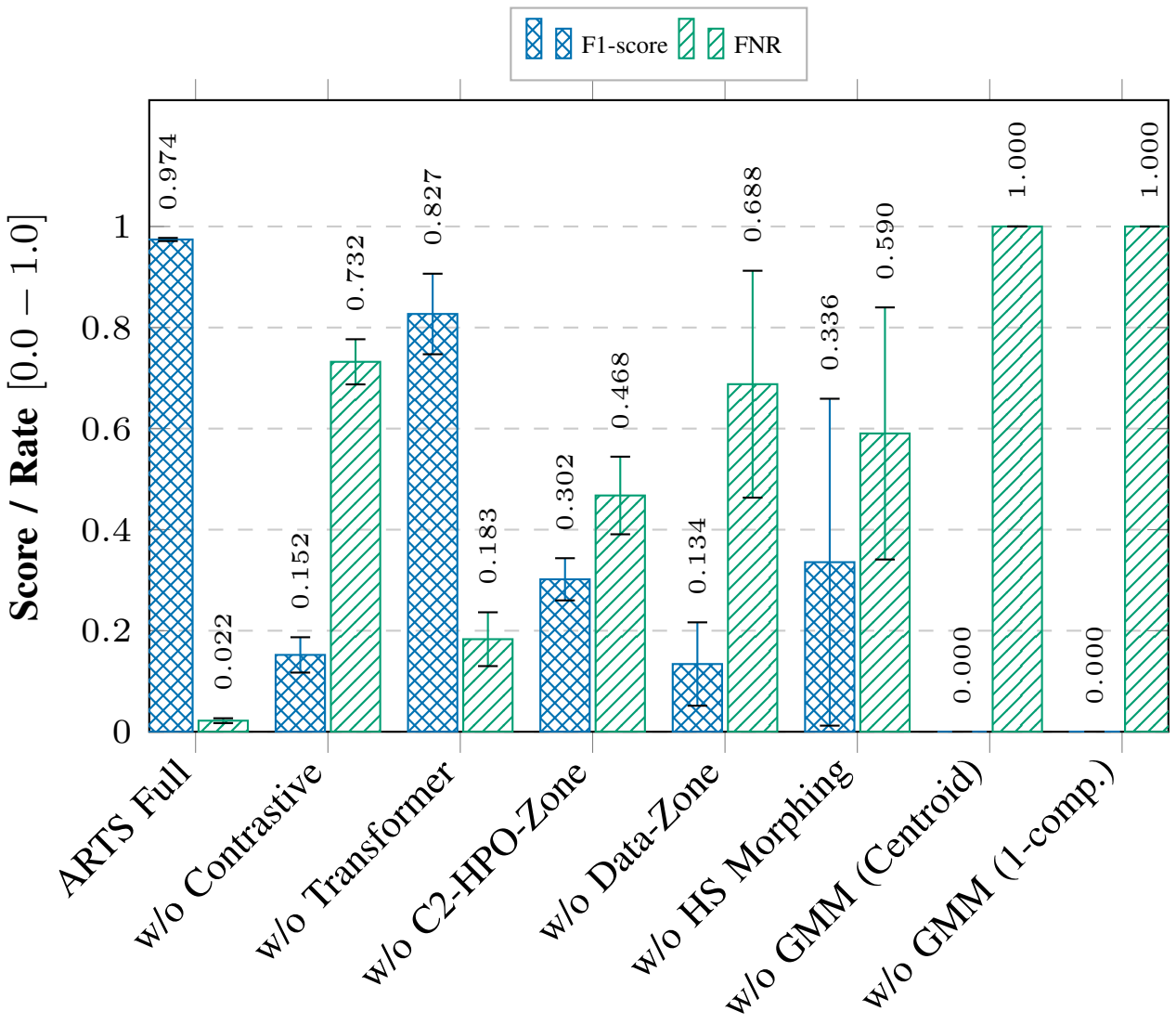

We use the first three runs of each configuration. Table~\ref{tab:ablation_f1} reports the mean and standard deviation of the F1-score of each configuration in each of the seven test scenarios, including unmodified traffic (\textit{Clean}). Figure~\ref{fig:ablation_phase4} shows the mean F1-score and mean \acs{fnr} for each configuration across the six obfuscation scenarios only. The \acs{fnr} is particularly informative when assessing robustness to evasion attempts because it measures the proportion of obfuscated malicious flows that escape detection.

\paragraph{Contrastive pre-training and record context}
Without contrastive pre-training, the detector performs poorly even on clean traffic. Across the six obfuscation scenarios, its mean \acs{fnr} rises from $2.2\%$ for the complete model to $73.2\%$. The \ac{gmm} therefore struggles to distinguish benign from malicious flows when fitted to embeddings from a randomly initialised encoder.

Removing the Transformer has a limited impact on clean traffic but reduces robustness to combined obfuscation. The detector retains a mean F1-score of $0.94$ on clean traffic, but this falls to $0.45$ when all five obfuscation techniques are combined. The complete model maintains a mean F1-score above $0.97$ in both cases. This suggests that modelling relationships between records before pooling is particularly valuable under combined obfuscation.

\paragraph{Domain-specific augmentation}
Replacing the protocol-specific augmentations with Gaussian jitter causes the detector to miss nearly half of the obfuscated malicious flows on average. Retaining only handshake morphing or only data-zone perturbations leads to even higher mean \acs{fnr} values. Both variants also perform poorly on clean traffic, particularly when data-zone perturbations are omitted. These results suggest that combining the two types of augmentation during pre-training improves detection on both clean and obfuscated traffic.

\paragraph{Benign-region scoring}
Replacing the two-component \ac{gmm} with either the distance to the global centroid or a single Gaussian reduces the mean F1-score to at most $0.0003$ across all seven scenarios. Both alternatives tend to assign lower scores to malicious flows than to benign ones. Reversing the ranking retrospectively raises the ROC-\acs{auc} above $0.78$ in every scenario for both variants. This improvement suggests that the embeddings still distinguish benign from malicious flows. With either alternative scorer, however, many malicious flows go undetected because their scores fall below the calibrated threshold.

\section{Discussion}
\label{sec:discussion}

\label{subsubsec:statistical_mimicry}
Under encrypted transport protocols such as TLS~1.3, payload contents are inaccessible to network-level traffic classifiers, which must rely exclusively on observable flow metadata. This restriction makes reliable traffic classification particularly challenging, as the available feature space is limited to packet-level metrics, such as packet lengths, inter-arrival times, and packet directions. The robustness of \ac{ourtool}, as well as that of any classifier operating exclusively on flow metadata, therefore depends on the existence of statistical discrepancies between benign and malicious traffic that remain observable despite encryption and potential adversarial manipulation.

This dependency exposes a fundamental limitation of metadata-based detection. An adversary capable of crafting malicious flows whose packet-level metrics are statistically indistinguishable from those of benign traffic can effectively remove the information available to distinguish the two classes. In this case, no metadata-only classifier can reliably discriminate between benign and malicious flows, regardless of its architecture or training procedure. Under complete distributional alignment, classification becomes theoretically no better than random guessing.

Achieving complete statistical mimicry may be challenging in practice, as it requires knowledge of the statistical characteristics of benign traffic in the target environment and may impose additional communication overhead or latency on the \ac{c2} channel. However, an adversary does not need to achieve perfect mimicry to impair detection. Even a partial increase in the overlap between benign and malicious traffic distributions may substantially reduce the discriminative power of metadata-based classifiers. The effectiveness of \ac{ourtool}, like that of any detection approach relying exclusively on flow metadata, ultimately depends on the statistical discrepancies that persist after adversarial manipulation and on the ability of the classifier to exploit them.
\section{Conclusions}\label{sec:conclusions}

The widespread adoption of \acs{tls}~1.3 and the introduction of \ac{ech} make it increasingly difficult to detect \ac{c2} communications by inspecting handshake fields that were previously transmitted in the clear. To address this challenge, we introduced \ac{ourtool}, an unsupervised detector that relies exclusively on observable flow metadata. This approach preserves the confidentiality of user communications by avoiding the need to decrypt traffic.

We evaluated \ac{ourtool} on a corpus of $815{,}533$ traffic flows, reserving $12{,}000$ for testing. On this held-out test set, \ac{ourtool} achieved a mean F1-score of $0.9734$ on clean traffic. The mean F1-score varied by only $0.31$ percentage points across the seven scenarios, which included clean traffic and six forms of protocol-compliant obfuscation.

The combination of high detection performance and robustness to the obfuscation techniques evaluated here makes \ac{ourtool} a promising candidate for deployment in operational networks. Because training and threshold calibration require no traffic labels, operators could retrain \ac{ourtool} on newly observed traffic with limited manual intervention as threats evolve.

\section*{Acknowledgements}
This work was supported by Ministero delle Imprese e del Made in Italy (IPCEI Cloud DM 27 giugno 2022 - IPCEI-CL-0000007) and European Union (Next Generation EU).

\ifnum\docstyle=0
    \bibliographystyle{elsarticle-num}
\else
    \bibliographystyle{IEEEtran}
\fi
\bibliography{biblio}

@IEEEtranBSTCTL{IEEEexample:BSTcontrol,
    CTLdash_repeated_names = "no"
}

@article{10964328,
	title        = {Robust Detection of Malicious Encrypted Traffic via Contrastive Learning},
	author       = {Shen, Meng and Wu, Jinhe and Ye, Ke and Xu, Ke and Xiong, Gang and Zhu, Liehuang},
	year         = 2025,
	journal      = {IEEE Transactions on Information Forensics and Security},
	volume       = 20,
	number       = {},
	pages        = {4228--4242}
}

@inproceedings{10.1145/3678890.3678921,
	title        = {Extending C2 Traffic Detection Methodologies: From TLS 1.2 to TLS 1.3-enabled Malware},
	author       = {Barradas, Diogo and Novo, Carlos and Portela, Bernardo and Romeiro, Sofia and Santos, Nuno},
	year         = 2024,
	booktitle    = {Proceedings of the 27th International Symposium on Research in Attacks, Intrusions and Defenses},
	location     = {Padua, Italy},
	publisher    = {Association for Computing Machinery},
	address      = {New York, NY, USA},
	series       = {RAID '24},
	pages        = {181–196},
	saveddoi          = {10.1145/3678890.3678921},
	isbn         = 9798400709593,
	numpages     = 16
}

@article{Jiang2025,
	title        = {A Real Network Environment Dataset for Traffic Analysis},
	author       = {Jiang, Wei and Zhang, Bin and Zhu, Qixun and Liao, Conghui and Wang, Wenyong},
	year         = 2025,
	journal      = {Scientific Data},
	volume       = 12,
	number       = 1,
	pages        = 756
}

@misc{sslconsensus,
	title        = {Security Standards and Name Changes in the Browser Wars},
	author       = {Tim Dierks},
	year         = 2014,
	howpublished = {\url{https://tim.dierks.org/2014/05/security-standards-and-name-changes-in.html}}
}

@misc{tls10,
	title        = {{The TLS Protocol Version 1.0}},
	author       = {Dierks, Tim and Allen, Christopher},
	year         = 1999,
	month        = {January},
	publisher    = {{RFC Editor}},
	number       = 2246,
	howpublished = {\url{https://www.rfc-editor.org/rfc/rfc2246.html}},
	school       = {{RFC Editor}},
	type         = {{RFC}}
}

@misc{tls11,
	title        = {{The Transport Layer Security (TLS) Protocol Version 1.1}},
	author       = {Dierks, Tim and Rescorla, Eric},
	year         = 2006,
	month        = {April},
	publisher    = {{RFC Editor}},
	number       = 4346,
	howpublished = {\url{https://www.rfc-editor.org/rfc/rfc4346.html}},
	school       = {{RFC Editor}},
	type         = {{RFC}}
}

@misc{tls12,
	title        = {{The Transport Layer Security (TLS) Protocol Version 1.2}},
	author       = {Dierks, Tim and Rescorla, Eric},
	year         = 2008,
	month        = {August},
	publisher    = {{RFC Editor}},
	number       = 5246,
	howpublished = {\url{https://www.rfc-editor.org/rfc/rfc5246.html}},
	school       = {{RFC Editor}},
	type         = {{RFC}}
}

@misc{tls13,
	title        = {{The Transport Layer Security (TLS) Protocol Version 1.3}},
	author       = {Rescorla, Eric},
	year         = 2018,
	month        = {August},
	publisher    = {{RFC Editor}},
	number       = 8446,
	howpublished = {\url{https://www.rfc-editor.org/rfc/rfc8446}},
	school       = {{RFC Editor}},
	type         = {{RFC}}
}

@misc{x509,
	title        = {{Internet X.509 Public Key Infrastructure Certificate and Certificate Revocation List (CRL) Profile}},
	author       = {Cooper, David and Santesson, Stefan and Farrell, Stephen and Boeyen, Sharon and Housley, Russ and Polk, Tim},
	year         = 2008,
	month        = {May},
	publisher    = {{RFC Editor}},
	number       = 5280,
	howpublished = {\url{https://www.rfc-editor.org/rfc/rfc5280}},
	school       = {{RFC Editor}},
	type         = {{RFC}}
}

@misc{rfc7685,
    title        = {{A Transport Layer Security (TLS) ClientHello Padding Extension}},
    author       = {Langley, Adam},
    year         = 2015,
    month        = oct,
    publisher    = {RFC Editor},
    number       = 7685,
    saveddoi          = {10.17487/RFC7685},
    url          = {https://www.rfc-editor.org/info/rfc7685},
    howpublished = {RFC 7685}
}

@inproceedings{MV-TFNET,
	title        = {MV-TFNet: Malware Traffic Detection Based on Multi-View Flow Sequence and Time-Frequency Feature Fusion},
	author       = {Li, Renjie and Zhou, Zhou and Zhang, Zhongyi and Guo, Jiang and Liu, Qingyun},
	year         = 2025,
	booktitle    = {2025 IEEE Symposium on Computers and Communications (ISCC)}
}

@inproceedings{offloading_to_nic,
	title        = {Offloading Encrypted C2 Traffic Mitigation to SmartNICs},
	author       = {Mazloum, Ali and Kfoury, Elie and Choueiri, Samia and AlSabeh, Ali and Crichigno, Jorge},
	year         = 2025,
	booktitle    = {2025 IEEE International Black Sea Conference on Communications and Networking (BlackSeaCom)}
}

@inproceedings{fingerprinting_the_shadows,
	title        = {Fingerprinting the Shadows: Unmasking Malicious Servers with Machine Learning-Powered TLS Analysis},
	author       = {Theofanous, Andreas and Papadogiannaki, Eva and Shevtsov, Alexander and Ioannidis, Sotiris},
	year         = 2024,
	booktitle    = {Proceedings of the ACM Web Conference 2024}
}

@misc{ech,
	title        = {{TLS Encrypted Client Hello}},
	author       = {Rescorla, Eric and Oku, Kazuho and Sullivan, Nick and Wood, Christopher A.},
	year         = 2026,
	month        = mar,
	publisher    = {RFC Editor},
	number       = 9849,
	saveddoi          = {10.17487/RFC9849},
	url          = {https://www.rfc-editor.org/info/rfc9849},
	howpublished = {RFC 9849},
	pagetotal    = 44
}

@misc{rfc9460,
	title        = {{Service Binding and Parameter Specification via the DNS (SVCB and HTTPS Resource Records)}},
	author       = {Schwartz, Ben and Bishop, Mike and Nygren, Erik},
	year         = 2023,
	month        = nov,
	publisher    = {RFC Editor},
	number       = 9460,
	url          = {https://www.rfc-editor.org/info/rfc9460},
	howpublished = {RFC 9460}
}

@article{tls_parameter_fingerprinting_variation,
	title        = {An Analysis of TLS Parameter Variation in Malware C2 Communication},
	author       = {Kanda, Atsushi and Hashimoto, Masaki and Okubo, Takao},
	year         = 2025,
	month        = 12,
	journal      = {Journal of Information Processing},
	volume       = 33,
	pages        = {1119--1127}
}

@inproceedings{reverse_shell_anomaly,
	title        = {TLS-Driven Reverse Shell Detection via Anomaly-Based Methods in Enterprise Network Traffic},
	author       = {Kapustin, Vsevolod and Paulauskas, Nerijus and Paulikas, \v{S}arūnas},
	year         = 2025,
	booktitle    = {IEEE EUROCON 2025 - 21st International Conference on Smart Technologies}
}

@article{self_correcting,
	title        = {When Unknown Threat Meets Label Noise: A Self-Correcting Framework},
	author       = {Meng, Qianwei and Yuan, Qingjun and Tao, Jing and Wang, Pinghui and Lu, Siqi and Li, Guangsong and Wang, Yongjuan and Guan, Xiaohong},
	year         = 2026,
	journal      = {IEEE Transactions on Dependable and Secure Computing},
	volume       = 23,
	number       = 1,
	pages        = {905--922}
}

@InProceedings{SimSeq,
author="Cheng, Jinghui
and Zeng, Fanping",
editor="Cha, Sang Kil
and Park, Jeongeun",
title="SimSeq: A Robust TLS Traffic Classification Method",
booktitle="Information Security",
year="2026",
publisher="Springer Nature Switzerland",
address="Cham",
pages="69--88",
isbn="978-3-032-08124-7"
}

@article{le-khac2020contrastive,
  author  = {Le-Khac, Phuc H and Healy, Graham and Smeaton, Alan F},
  title   = {Contrastive Representation Learning: A Framework and Review},
  journal = {IEEE Access},
  volume  = {8},
  pages   = {193907--193934},
  year    = {2020},
  saveddoi     = {10.1109/ACCESS.2020.3031549}}

@article{oord2018representation,
  author  = {van den Oord, Aaron and Li, Yazhe and Vinyals, Oriol},
  title   = {Representation Learning with Contrastive Predictive Coding},
  journal = {arXiv:1807.03748},
  year    = {2018}}

@INPROCEEDINGS{11023502,
  author={Wickramasinghe, Nimesha and Shaghaghi, Arash and Tsudik, Gene and Jha, Sanjay},
  booktitle={2025 IEEE Symposium on Security and Privacy (SP)}, 
  title={SoK: Decoding the Enigma of Encrypted Network Traffic Classifiers}, 
  year={2025},
  volume={},
  number={},
  pages={1825-1843},
  saveddoi={10.1109/SP61157.2025.00165}}

@article{MontazeriShatoori2020DetectionOD,
  title={Detection of DoH Tunnels using Time-series Classification of Encrypted Traffic},
  author={Mohammadreza MontazeriShatoori and Logan Davidson and Gurdip Kaur and Arash Habibi Lashkari},
  journal={2020 IEEE Intl Conf on Dependable, Autonomic and Secure Computing, Intl Conf on Pervasive Intelligence and Computing, Intl Conf on Cloud and Big Data Computing, Intl Conf on Cyber Science and Technology Congress (DASC/PiCom/CBDCom/CyberSciTech)},
  year={2020}
}

@misc{ArtsRepo,
  author       = {Elia Ziviani},
  title        = {{ARTS}: AML Robust TLS Sentinel},
  year         = {2026},
  howpublished = {GitHub repository},
  url          = {https://github.com/daisyfbk/ARTS-Aml_Robust_Tls_Sentinel}
}

@INPROCEEDINGS{fingerprint1,
  author={McGrew, David and Anderson, Blake},
  booktitle={2016 IEEE 24th International Conference on Network Protocols (ICNP)}, 
  title={Enhanced telemetry for encrypted threat analytics}, 
  year={2016}
}

@Article{fingerprint2,
    AUTHOR = {Thomson, Amanda and Maglaras, Leandros and Moradpoor, Naghmeh},
    TITLE = {A Novel TLS-Based Fingerprinting Approach That Combines Feature Expansion and Similarity Mapping},
    JOURNAL = {Future Internet},
    VOLUME = {17},
    YEAR = {2025},
    NUMBER = {3},
    ARTICLE-NUMBER = {120}
}

@inproceedings{activeprobing1,
    author = {Davanian, Ali and Faloutsos, Michail and Lindorfer, Martina},
    title = {C2Miner: Tricking IoT Malware into Revealing Live Command \& Control Servers},
    year = {2024},
    isbn = {9798400704826},
    publisher = {Association for Computing Machinery},
    address = {New York, NY, USA},
    saveddoi = {10.1145/3634737.3644992},
    booktitle = {Proceedings of the 19th ACM Asia Conference on Computer and Communications Security},
    pages = {112–127},
    numpages = {16},
    location = {Singapore, Singapore},
    series = {ASIA CCS '24}
}

@inproceedings{activeprobing2,
  title={BotScan: An adaptive active probing approach for identifying live IoT Botnet C2 servers at scale},
  author={S. M. Maksudul Alam and Vivek Jain and Zhaowei Tan and Srikanth V. Krishnamurthy and Michalis Faloutsos},
  year={2026},
  url={https://api.semanticscholar.org/CorpusID:291334582}
}

@inproceedings{anomaly1,
    author = {Hong, Yuqin and Zhang, Xiaoquan and Bai, Yi and Cui, Lin},
    title = {Malicious QUIC C2 Traffic Detection based on Random Forest in Programmable Data Plane},
    year = {2025},
    booktitle = {Proceedings of the ACM CoNEXT Workshop on In-Network Computing and AI for Distributed Systems},
    pages = {21–27},
    numpages = {7}
}

@article{anomaly2,
    title = {Anomaly Detection in Imbalanced Encrypted Traffic with Few Packet Metadata-Based Feature Extraction},
    journal = {CMES - Computer Modeling in Engineering and Sciences},
    volume = {141},
    number = {1},
    pages = {585-607},
    year = {2024},
    issn = {1526-1492},
    author = {Min-Gyu Kim and Hwankuk Kim}
}

@INPROCEEDINGS{ml1,
  author={Marín, Gonzalo and Casas, Pedro and Capdehourat, Germán},
  booktitle={2019 IEEE Security and Privacy Workshops (SPW)}, 
  title={Deep in the Dark - Deep Learning-Based Malware Traffic Detection Without Expert Knowledge}, 
  year={2019},
  volume={},
  number={},
  pages={36-42}
}

@INPROCEEDINGS{ml2,
  author={Wei Wang and Ming Zhu and Xuewen Zeng and Xiaozhou Ye and Yiqiang Sheng},
  booktitle={2017 International Conference on Information Networking (ICOIN)}, 
  title={Malware traffic classification using convolutional neural network for representation learning}, 
  year={2017},
  volume={},
  number={},
  pages={712-717}
}

@article{kahana2026fast,
  author  = {Kahana, Yizhak and Stein, Yaakov J. and Glickman, Oren},
  title   = {Fast Real-World Classification of {ECH}-Enabled Applications},
  journal = {IEEE Transactions on Machine Learning in Communications and Networking},
  volume  = {4},
  pages   = {337--350},
  year    = {2026}
}
\flushcolsend

\end{document}